\documentclass[12pt]{iopart}

\makeatletter
\def\footnoterule{\kern-3\p@
  \hrule \@width 1in \kern 2.6\p@}
\makeatother

\expandafter\let\csname equation*\endcsname\relax
\expandafter\let\csname endequation*\endcsname\relax

\pdfoutput=1

\usepackage[T1]{fontenc}
\usepackage{graphicx}
\usepackage[margin={2.5cm,0cm},font=small,labelfont=bf]{caption}
\usepackage{color}
\usepackage[backref=none]{hyperref}
\hypersetup{
  colorlinks,
  citecolor=red,
  filecolor=black,
  linkcolor=blue,
  urlcolor=magenta
}
\usepackage{amssymb,amsfonts,amsmath}
\usepackage{mathtools}
\mathtoolsset{showonlyrefs=true}
\usepackage{cite}

\newcommand{\kappas}{\kappa_{\textsc{s}}}
\newcommand{\kappad}{\kappa_{\textsc{d}}}
\newcommand{\tkappad}{\widetilde{\kappa}_{\textsc{d}}}
\newcommand{\cL}[1][{}]{\mathcal{L}_{#1}}
\newcommand{\sfR}{\mathsf{R}}
\newcommand{\sfQ}{\mathsf{Q}}
\newcommand{\sfq}{\mathsf{q}}

\newcommand{\tsfR}{\widetilde{\mathsf{R}}}
\newcommand{\tsfr}{\widetilde{\mathsf{r}}}
\newcommand{\tsfQ}{\widetilde{\mathsf{Q}}}
\newcommand{\tsfq}{\widetilde{\mathsf{q}}}
\newcommand{\avgeq}[1]{\langle #1 \rangle_{\textsc{eq}}}
\newcommand{\bigavgeq}[1]{\Big \langle #1 \Big \rangle_{\!\!\textsc{eq}}\!\!}
\newcommand{\avgneq}[1]{\langle #1 \rangle_{\textsc{neq}}}
\newcommand{\braketH}[2]{\langle #1\,\vert\,#2 \rangle_{\mathcal{H}}}
\newcommand{\braketC}[2]{\langle #1\,\vert\, #2 \rangle_{\mathcal{C}}}
\newcommand{\Peq}{P_\textsc{eq}}
\newcommand{\deltak}{\delta^\textsc{k}}
\newcommand{\hL}{\widehat{L}}
\newcommand{\hA}{\widehat{A}}
\newcommand{\htau}{\widehat{\tau}}
\newcommand{\Psist}{\Psi_\textsc{{st}}}
\newcommand{\gammars}[1]{\gamma^{(#1)}}
\newcommand{\tgammars}[1]{\widetilde{\gamma}^{(#1)}}
\newcommand{\un}{\underline{n}}
\newcommand{\ueps}{\underline{\epsilon}}
\newcommand{\Div}{\mathrm{Div}\,}
\newcommand{\hD}{\widehat{D}}
\newcommand{\hR}{\widehat{R}}

\allowdisplaybreaks

\begin{document}

\title[Complementary variational principles for the thermal conductivity]
{Complementary variational principles for the thermal conductivity
  of stochastic energy exchange processes}

\author{Pierre Gaspard and Thomas Gilbert}
\address{
  Center for Nonlinear Phenomena and Complex Systems,\\
  Universit\'e Libre de Bruxelles, C.~P.~231, Campus Plaine,
  B-1050 Brussels, Belgium
}

\ead{\mailto{gaspard.pierre@ulb.be}, 
\mailto{thomas.gilbert@ulb.be}}

\begin{abstract}
  We consider Markov jump processes describing stochastic energy
  exchanges between neighbouring cells of a one-dimensional lattice. 
  Starting from the Helfand moment, we derive a Green--Kubo formula
  for their thermal conductivity, which splits into a static and a
  dynamic contribution. The dynamic contribution is negative and is
  the subject of a variational principle whose trial functions yield
  upper bounds on the conductivity. To rule out an exact compensation
  of the two contributions, we establish a complementary principle,
  analogous to the Thomson principle of homogenization theory, 
  which expresses the conductivity as a maximum over flows with
  telescoping divergence and yields lower bounds. Both principles
  share the same optimum, the part of the nonequilibrium steady state
  that carries the current. For a model whose exchange rate grows as
  the square root of the energies, the lower bounds prove that the
  conductivity is strictly positive, and, within numerical accuracy,
  both families of bounds converge towards a dynamic contribution
  about $10^{4}$ times smaller than the static one.
\end{abstract}

\noindent{\it Keywords\/}: exact results, heat conduction, stochastic
particle dynamics, transport processes / heat transfer

\submitto{J. Stat. Mech.}

\maketitle

\section{Introduction \label{sec:intro}}

The derivation of Fourier's law of heat conduction from the
microscopic dynamics of a many-body system remains one of the
outstanding problems of nonequilibrium statistical mechanics
\cite{Bonetto:2000Fourier, Dhar:2008Heat, Lepri:2003Thermal}.
In such systems, the thermal conductivity can be expressed by the
Green--Kubo formula as the time integral of the autocorrelation of the
heat current or, equivalently, by the Helfand formula as the rate of
growth of the variance of the Helfand moment, the first moment of the 
energy profile, whose increments measure the energy transported across
the system \cite{Green:1954Markoff, Kubo:1957Statistical,
  Helfand:1960p18123}. Such expressions are exact, but their
evaluation requires control over time correlations which are 
generally out of reach of analytic methods.

A route around this difficulty is offered by systems in which energy
is carried by localized degrees of freedom that interact only rarely.
In the limit of rare interactions \cite{Dolgopyat:2011Energy}, the
dynamics reduces to a Markov jump process of energy exchanges between
neighbouring cells,  
characterized by a kernel which specifies the rate at which a given
amount of energy is transferred between two cells as a function of
their energies \cite{Gaspard:2008PRLHeat, Gaspard:2008NJPHeat,
  Gaspard:2008Onthe, Gaspard:2009Heat, Grigo:2012MixingRate,
  Gilbert:2017heat, Gaspard:2017Dynamical, Balint:2017Limiting}.  
The Kipnis--Marchioro--Presutti (KMP) model \cite{Kipnis:1982Heat},
in which the energy of a pair of cells is uniformly redistributed at
a constant rate, is the best-known example of such processes. Its
current takes a gradient form, that is, it is the difference between a
local function and its translate, which makes it possible to compute
its conductivity exactly and to establish Fourier's law in the
hydrodynamic limit.

Most energy exchange processes, including those derived from
mechanical models, are not of gradient type. For such processes, the
Green--Kubo formula splits into two parts
\cite{Spohn:1991Large, Sasada:2016Thermal}: a static contribution,
given by an equilibrium average which is easily computed, and a
dynamic contribution, which involves the time correlations of the
current. Building on the work of Varadhan on non-gradient systems
\cite{Varadhan:1997p282, kipnis:2013scaling,
  Komorowski:2012Fluctuations}, the dynamic contribution can be
expressed as the solution of a variational problem, an infimum over
local trial functions \cite{Spohn:1991Large}. Restricting the trial
functions to finite-dimensional spaces yields a decreasing sequence of
upper bounds on the conductivity. This approach was used in
reference~\cite{Gaspard:2017Dynamical} to evaluate the dynamic
contribution for a process describing energy exchanges between locally
confined hard spheres. In references~\cite{Arita:2017Variational,
  Arita:2018Bulk}, 
similar ideas were used to compute the diffusivity of non-gradient
generalized exclusion processes. Upper bounds, however, have a basic
limitation: since the dynamic contribution is negative, they cannot
rigorously rule out that it exactly compensates the static
contribution, in which case the conductivity would vanish and
transport would be subdiffusive. 

The purpose of this paper is to complete this variational
characterization with a complementary principle which yields lower
bounds. For an alternating chain of balls and pistons
\cite{Balint:2017Limiting}, Gao \cite{Gao:2026Nonlinear} obtained a
lower bound on the conductivity from an explicit flow whose divergence
telescopes. Such bounds follow from a complementary variational
principle, in which the conductivity is a maximum over flows of this
kind. For reversible lattice gases, this principle was recently
formulated by Shapira \cite{Shapira:2026Thomson}, who applied it to a
kinetically constrained lattice gas, improving the known lower bounds
on its diffusion coefficient. Here, we formulate it for stochastic energy
exchange processes, identify its optimum, common to both principles,
with the part of the nonequilibrium steady state that carries the
current, and use it, as suggested in
reference~\cite{Shapira:2026Thomson}, to compute systematic lower
bounds which, within numerical accuracy, appear to approach the same
value as the upper bounds. 
The pair of principles is the analogue, for stochastic lattice
dynamics, of the Dirichlet and Thomson principles of homogenization
theory \cite{Jikov:1994Homogenization, Milton:2002Composites,
  Komorowski:2012Fluctuations}, whose simplest trial functions give the
Wiener bounds on the effective conductivity of a composite medium.

The paper is organized as follows. In sections~\ref{sec:model} and
\ref{sec:GK}, we derive the Green--Kubo formula for stochastic energy
exchange processes directly from the Helfand moment, using the
martingale decomposition of the energy increments. In
sections~\ref{sec:forvar} and \ref{sec:dual}, we obtain two
complementary variational principles for the thermal conductivity and
show that they share the same optimum, which is, up to
normalization, the part of the nonequilibrium steady state 
that carries the current. We also give a sufficient local condition
for trial functions of the complementary principle to be
admissible. For the KMP model, as shown in \sref{sec:kmp}, the
simplest trial functions of both principles coincide and 
give the conductivity exactly. A non-gradient model whose exchange
rate grows as the square root of the energies is considered in
\sref{sec:audela}. While a single admissible trial function proves
that the  conductivity is strictly positive, sequences of upper and
lower bounds obtained from families of trial functions can be
extrapolated to estimate the actual value of the conductivity. The
extrapolations of both families of bounds are found to converge to the
same value of the dynamic contribution, about $10^{4}$ times smaller
than the static one. These estimates agree with nonequilibrium
steady-state simulations. We conclude in \sref{sec:conclusion}.  

\section{Stochastic energy exchange processes
  \label{sec:model}}

We consider a one-dimensional lattice of cells of volume $\ell$, each
indexed by an integer $l$ and characterized by its energy
$\epsilon_{l}\geq0$. The energies evolve 
through random exchanges between neighbouring cells: the pair of
energies $(\epsilon_{l},\epsilon_{l+1})$ changes to
$(\epsilon_{l}-\eta,\epsilon_{l+1}+\eta)$, with
$-\epsilon_{l+1}\leq\eta\leq\epsilon_{l}$, according to the rate
density given by the stochastic kernel
\begin{equation}
  \label{eq:anykernel}
  W_{\eta}(\epsilon_{l},\epsilon_{l+1})
  \coloneqq
  W(\epsilon_{l},\epsilon_{l+1}\to\epsilon_{l}-\eta,\epsilon_{l+1}+\eta)
  \,.
\end{equation}
The energy configuration thus evolves as a Markov jump
process, whose generator is given by
equations~\eqref{eq:hatL}--\eqref{eq:hatLl} below. 

We assume that the kernel satisfies detailed balance with respect to
a product equilibrium measure,
$\Peq(\ueps) \coloneqq \prod_{l} p_{T}(\epsilon_{l})$, at temperature $T$,
\begin{equation}
  \label{eq:detailedbalance}
  \Peq(\epsilon_{0}, \epsilon_{1}) \,
  W_{\eta}(\epsilon_{0},\epsilon_{1})
  =
  \Peq(\epsilon_{0} -\eta, \epsilon_{1} + \eta) \,
  W_{-\eta}(\epsilon_{0} -\eta,\epsilon_{1} +\eta)
  \,.
\end{equation}
Averages with respect to $\Peq$ are denoted by $\avgeq{\cdot}$. We use
units in which Boltzmann's constant is unity.

Observables are functions $f(\ueps)$ of the energy configuration
$\ueps=\{\epsilon_{l}\}_{l\in\mathbb{Z}}$ and are said
to be local if they depend on only finitely many of the energies
$\epsilon_{l}$. The local functions considered below are moreover
square integrable with respect to the equilibrium measure, as are the
polynomials used in the computation of the bounds.
The generator of the process, which governs the evolution of
observables, is the operator
\begin{equation}
  \label{eq:hatL}
  \hL = \sum_{l\in\mathbb{Z}} \hL_l\,.
\end{equation}
Each $\hL_{l}$ acts on the pair of adjacent cells $(l,\,l+1)$,
\begin{equation}
  \label{eq:hatLl}
  \hL_{l} f(\ueps)
  \coloneqq
  \int_{-\epsilon_{l+1}}^{\epsilon_{l}} \rmd\eta
  \, W_{\eta}(\epsilon_{l},\epsilon_{l+1}) \,
  \hD_{l,l+1,\eta}f (\ueps)
  \,,
\end{equation}
through the exchange operator
\begin{equation}
  \label{eq:exchop}
  \hD_{l,l+1,\eta}f (\ueps) \coloneqq f_{l,l+1,\eta}(\ueps) - f(\ueps)\,.
\end{equation}
Here $f_{l,l+1,\eta}$ is the function of $\ueps$ obtained from $f$ by
subtracting $\eta$ from its argument in position $l$ and adding
$\eta$ to its argument in position $l+1$, whichever energies occupy
these positions,
\begin{equation}
  \label{eq:fleta}
  f_{l,l+1,\eta}(\ueps)
  \coloneqq
  f(\dots,{}_{l}(\epsilon_{l}-\eta),{}_{l+1}(\epsilon_{l+1}+\eta),\dots)
  \,,
\end{equation}
where the subscript on the left of a variable indicates the lattice
position it occupies. In $\ueps$, position $l$ is occupied by
$\epsilon_{l}$, so that position and energy index coincide; they
differ once a translation is applied.

Detailed balance \eqref{eq:detailedbalance} implies that, for all local
functions $f$ and $g$,
\begin{equation}
  \label{eq:fLg}
  \avgeq{f\,\hL_{l}\,g} =
  \avgeq{g\,\hL_{l}\,f}
  \,.
\end{equation}
That is to say, each $\hL_{l}$, and therefore
$\hL$, is symmetric with respect to the equilibrium measure. In
particular, setting $g\equiv1$, for which $\hL_{0}\,g = 0$, gives
$\avgeq{\hL_{l}\,f} = 0$.

To verify this result, note that, by  
definition of the local evolution operator \eqref{eq:hatLl},
\[
  \avgeq{g\,\hL_{0}\,f}
  =
  \int\rmd\ueps\,\Peq(\ueps)\int\rmd\eta\,
  W_{\eta}(\epsilon_{0},\epsilon_{1})\,
  \big[g(\ueps)\,f_{0,1,\eta}(\ueps) - g(\ueps)\,f(\ueps)\big]
  \,.
\]
Now use detailed balance \eqref{eq:detailedbalance} and change
variables $(\ueps,\eta)\to(\tilde{\ueps},-\eta)$, where
$\tilde{\epsilon}_{0} = \epsilon_{0} - \eta$,
$\tilde{\epsilon}_{1} = \epsilon_{1} + \eta$ and, otherwise,
$\tilde{\epsilon}_{k} = \epsilon_{k}$,
which maps the range $-\epsilon_{1}\leq\eta\leq\epsilon_{0}$ onto
itself. The first term on the right-hand side of the above equation
satisfies 
\[
  \int\rmd\ueps\,\Peq(\ueps)\int\rmd\eta\,
  W_{\eta}(\epsilon_{0},\epsilon_{1})\,g(\ueps)\,f_{0,1,\eta}(\ueps)
  =
  \int\rmd\ueps\,\Peq(\ueps)\int\rmd\eta\,
  W_{\eta}(\epsilon_{0},\epsilon_{1})\,f(\ueps)\,g_{0,1,\eta}(\ueps)
  \,,
\]
which gives equation \eqref{eq:fLg}.

We introduce the translation operator $\htau$, whose action shifts the
configuration by one position to the left, so that
\begin{equation}
  \label{eq:transop}
  \htau^{k} f(\ueps)
  \coloneqq
  f(\ueps')\,,
  \qquad
  \epsilon'_{l} \coloneqq \epsilon_{l+k}\,,
\end{equation}
as in reference~\cite{Gaspard:2017Dynamical}. Thus
$\htau^{k} f(\ueps) =
f(\dots,{}_{-k}\epsilon_{0},{}_{-k+1}\epsilon_{1},\dots)$
and position $-k$ is now occupied by $\epsilon_{0}$.
In particular, applied to $f_{l,l+1,\eta}$, the translation replaces
each $\epsilon_{j}$ by $\epsilon_{j+k}$, while the increments $-\eta$
and $+\eta$ remain at positions $l$ and $l+1$,
\begin{equation}
  \label{eq:transopfkl}
  \htau^{k} f_{l,l+1,\eta}(\ueps)
  =
  f(\dots,{}_{l}(\epsilon_{l+k}-\eta),{}_{l+1}(\epsilon_{l+k+1}+\eta),\dots)
  \,.
\end{equation}
For $l=-k$, this gives
\begin{equation}
  \label{eq:transopfl}
  \htau^{k} f_{-k,-k+1,\eta}(\ueps)
  =
  f(\dots,{}_{-k}(\epsilon_{0}-\eta),{}_{-k+1}(\epsilon_{1}+\eta),\dots)
  \,.
\end{equation}

More generally, the translation \eqref{eq:transop} acts separately on
the two functions $f_{l,l+1,\eta}$ and $f$ that make up the action of the
exchange operator \eqref{eq:exchop}, the exchange $\eta$ being
performed between cells $l$ and $l+1$. By \eqref{eq:exchop},
\eqref{eq:transop} and \eqref{eq:transopfl}, we have
\begin{align}
  \htau^{k}\,\hD_{-k,-k+1,\eta}\, f(\ueps)
  &=
    \htau^{k} f_{-k,-k+1,\eta}(\ueps) - \htau^{k} f(\ueps)
    \,,\cr
  &=
    f(\dots,{}_{-k}(\epsilon_{0}-\eta),{}_{-k+1}(\epsilon_{1}+\eta),\dots)
    - f(\dots,{}_{-k}\epsilon_{0},{}_{-k+1}\epsilon_{1},\dots)
    \,,
\end{align}
which is also the effect on $\htau^{k}f$ of an exchange $\eta$ between
cells $0$ and $1$. The general expression \eqref{eq:transopfkl}
likewise gives, for any pair of cells, $\htau^{k}\,\hD_{l,l+1,\eta} =
\hD_{l+k,l+k+1,\eta}\,\htau^{k}$.  
Acting with the translation operator \eqref{eq:transop}
on equation \eqref{eq:hatLl}, which maps
$W_{\eta}(\epsilon_{l},\epsilon_{l+1})$ onto
$W_{\eta}(\epsilon_{l+k},\epsilon_{l+k+1})$, we then have, using the
above argument,
\begin{align}
  \htau^{k}\,\hL_{l} f(\ueps)
  &=
    \int\rmd\eta\,W_{\eta}(\epsilon_{l+k},\epsilon_{l+k+1})\,
    \htau^{k}\,\hD_{l,l+1,\eta} f(\ueps)
    \,,\cr
  &=
    \int\rmd\eta\,W_{\eta}(\epsilon_{l+k},\epsilon_{l+k+1})\,
    \hD_{l+k,l+k+1,\eta}\,\htau^{k} f(\ueps)
    \,,\cr
  &=
    \hL_{l+k}\,\htau^{k} f(\ueps)
    \,,
\end{align}
which is to say that the two operators commute according to
the rule:
\begin{equation}
  \label{eq:tauL}
  \htau^{k}\,\hL_{l}
  =
  \hL_{l+k}\,\htau^{k}
  \,.
\end{equation}

Among the observables of interest, the energy current between cells
$0$ and $1$ is the first moment of the kernel,
\begin{align}
  \label{eq:current}
  j(\ueps)
  &\coloneqq
    \int_{-\epsilon_{1}}^{\epsilon_{0}} \rmd\eta\,\eta\,
    W_{\eta}(\epsilon_{0},\epsilon_{1})
    \,,\cr
  &=
    \hL_{0}\,\epsilon_{1}
    \,.
\end{align}
Likewise, by the commutation \eqref{eq:tauL}, the current between
cells $l$ and $l+1$ is $\htau^{l}j(\ueps) = \hL_{l}\,\epsilon_{l+1}$,
so that the evolution operator acting on the energy of cell $l$ is the
difference 
\begin{equation}
  \label{eq:Leps}
  \hL\,\epsilon_{l}
  =
  \htau^{l-1}j(\ueps) - \htau^{l}j(\ueps)
  \,.
\end{equation}
By detailed balance, $\avgeq{j}=0$.

Finally, we define the operator
\begin{equation}
  \label{eq:cD}
  \hD_{\eta} f (\ueps)
  \coloneqq
  \sum_{k\in\mathbb{Z}} \hD_{0,1,\eta} \, \htau^{k} \, f(\ueps)
  \,,
\end{equation}
which measures the variation, under an exchange $\eta$ between cells
$0$ and $1$, of the sum of the translates of $f$. For a local function
$f$, only a finite number of terms contribute to this sum.

\section{Green--Kubo formula from the Helfand moment
  \label{sec:GK}}

The Green--Kubo formula is usually obtained by assuming that the time
correlations of the current decay fast enough for their integral to
converge. We derive it instead from the Helfand formula, which
expresses the conductivity through the growth of the variance of the
Helfand moment, whose increments measure the energy transported across
the lattice. The Helfand formula involves two limits, first of
infinite system size, then of infinite time. The former, taken in
\sref{sec:taille}, reduces the variance to a sum of correlations of
energy increments weighted by the squared distance between cells. In
the latter, taken in \sref{sec:temps}, the martingale decomposition of
the energy increments splits the conductivity into a static
contribution, given by an equilibrium average, and a dynamic
contribution, given by the time correlations of the current, without any
assumption on their decay. 

\subsection{Infinite system size \label{sec:taille}}

The thermal conductivity is given by the Helfand formula
\cite{Helfand:1960p18123},
\begin{equation}
  \label{eq:Helfand}
  \kappa(T) = \lim_{t\to \infty}\lim_{N\to\infty}
  \frac{1}{2\,t\, V_{N} \, T^{2}}
  \avgeq{\left[G(t)-G(0)\right]^2}\,,
\end{equation}
where $G$ is the Helfand moment associated with energy transport and
$V_{N}$ the volume of the system. On a lattice
$\cL[N] = \{-N/2,\dots, N/2\}$ of $N+1$ cells, closed at its ends,
$V_{N} = (N+1)\,\ell$ and
\begin{equation}
  \label{eq:G}
  G(t) \coloneqq \ell \sum_{l\in\cL[N]} l \,
  \epsilon_{l}(t)\,.
\end{equation}
Let $\Delta G(t) \coloneqq G(t) - G(0)$ measure the energy transported
across the lattice up to time $t$ and $\Delta\epsilon_{l}(t) \coloneqq
\epsilon_{l}(t) - \epsilon_{l}(0)$ denote the local change in energy. 
Each exchange of an amount $\eta$ from cell $l$ to cell $l+1$
contributes $\ell\,\eta$ to $\Delta G(t)$.
The right-hand side of equation \eqref{eq:Helfand} thus involves
\begin{equation}
  \label{eq:Helfandformula1}
  \frac{1}{N+1}\avgeq{\Delta G(t)^2}
  = \frac{\ell^{2}}{N+1}
  \sum_{i,j\in\cL[N]} i\,j\,
  \avgeq{\Delta\epsilon_{i}(t)\,\Delta\epsilon_{j}(t)}
  \,.
\end{equation}
By energy conservation, $\sum_{i\in\cL[N]}\Delta\epsilon_{i}(t) =
0$. Writing $i\,j = \tfrac{1}{2}(i^{2}+j^{2}) -
\tfrac{1}{2}(i-j)^{2}$, the two terms in $i^{2}$ and $j^{2}$ are each
multiplied by this sum and vanish, so that equation
\eqref{eq:Helfandformula1} becomes 
\begin{equation}
  \label{eq:Helfandformula2}
  \frac{1}{N+1}\avgeq{\Delta G(t)^2}
  = -\frac{\ell^{2}}{2\,(N+1)}
    \sum_{i,j\in\cL[N]} (i-j)^{2}\,
    \avgeq{\Delta\epsilon_{i}(t)\,\Delta\epsilon_{j}(t)}\,.
\end{equation}
At fixed $t$ and for $N$ large, translation invariance holds in the
bulk, where the average depends only on the 
difference $l = i-j$. Close to the ends, this is not the case, but the
relative number of such pairs of cells vanishes as $N\to\infty$. Since,
for each $l$, there are $N+1-|l|$ pairs of cells such that  $i-j = l$,
the limit $N\to\infty$ of equation \eqref{eq:Helfandformula2} gives 
\begin{equation}
  \lim_{N\to\infty}\frac{1}{N+1}\avgeq{\Delta G(t)^2}
  = -\frac{\ell^{2}}{2}\sum_{l\in\mathbb{Z}} l^{2}\,
  \avgeq{\Delta\epsilon_{l}(t)\,\Delta\epsilon_{0}(t)}\,.
\end{equation}
Equation \eqref{eq:Helfand} therefore transposes to
\begin{equation}
  \label{eq:kappa}
  \kappa(T) =
  -\frac{\ell}{4\,T^{2}} \lim_{t\to\infty} \frac{1}{t}
  \sum_{l\in\mathbb{Z}} l^{2}
  \avgeq{
    \Delta\epsilon_{l}(t)\,\Delta\epsilon_{0}(t)}\,.
\end{equation}
The same result holds on a periodic lattice, provided the Helfand
moment accounts for the energy that crosses the bond between cells
$N/2$ and $-N/2$. Without this correction, each such crossing would change
$G$ by $N\ell$ times the energy exchanged, and $\avgeq{\Delta
  G(t)^2}/(N+1)$ would diverge as $N\to\infty$. 

\subsection{Infinite-time limit \label{sec:temps}}

Along a stochastic trajectory of the process, let
$j_{l,l+1}(t) \coloneqq \htau^{l}j[\ueps(t)]$
and
$J_{l,l+1}(t) \coloneqq \int_{0}^{t} \rmd t'\,j_{l,l+1}(t')$. By
\eqref{eq:Leps}, the energy increment decomposes as
\begin{equation}
  \label{eq:eMj}
  \Delta\epsilon_{l}(t)
  =
  J_{l-1,l}(t) - J_{l,l+1}(t) + M_{l}(t)
  \,,
\end{equation}
where $M_{l}(t)$ is a martingale, with $\avgeq{M_{l}(t)} = 0$
\cite{Pinsky:2011Introduction, Spohn:1990Tracer, Spohn:1991Large,
  Basile:2009p287}. For a stationary process, the covariance of two
such martingales grows linearly with time
\cite{Sasada:2016Thermal},
$\avgeq{M_{l}(t)\, M_{0}(t)} = t\,\avgeq{\Gamma(\epsilon_{l},\epsilon_{0})}$,
where $\Gamma(f,g) \coloneqq \hL(f\,g) - f\,\hL \,g - g\,\hL \,f$ is the
\emph{carr\'e du champ} operator. Since $\avgeq{\hL(f\,g)} = 0$ and $\hL$ is
symmetric, equation \eqref{eq:Leps} with $l=0$ gives
\begin{equation}
  \label{eq:avgMM}
  \avgeq{M_{l}(t)\, M_0(t)}
  =
  -2\, t\, \avgeq{ \epsilon_{l}
    \left[ \htau^{-1}j(\ueps) - j(\ueps) \right] }
  \,.
\end{equation}

On the other hand, substituting \eqref{eq:eMj} into the left-hand side
of \eqref{eq:avgMM} produces the term
$\avgeq{\Delta \epsilon_{l}(t) \Delta \epsilon_{0}(t)}$ of
\eqref{eq:kappa}, the correlations between integrated currents, and
cross terms of the form
$\avgeq{\Delta \epsilon_{l}(t) \, J_{k-1,k}(t)}$. The latter vanish,
since $\Delta\epsilon_{l}(t)$ is odd under time reversal whereas
$J_{k-1,k}(t)$ is even \cite{Spohn:1991Large}. Multiplying by
$l^{2}/t$ and summing over $l$, we obtain
\begin{equation}
  \label{eq:suml2avgMM}
  - \frac{1}{t}\,\sum_{l\in\mathbb{Z}} l^2 \avgeq{
    \Delta \epsilon_{l}(t) \Delta \epsilon_{0}(t) }
  =
  2\, \avgeq{ (\epsilon_{0} - \epsilon_{1})\,j(\ueps) }
  - \frac{2}{t}\, \sum_{l\in\mathbb{Z}} \avgeq{J_{l,l+1}(t) \, J_{0,1}(t)}
  \,.
\end{equation}
Only the terms $l=-1$ and $l=1$ contribute to the first term on the
right-hand side: $\avgeq{\epsilon_{l}\,\htau^{-1}j}$ vanishes for
$l\neq-1,0$, and so does $\avgeq{\epsilon_{l}\,j}$ for $l\neq0,1$,
while the term $l=0$ carries the factor $l^{2}=0$.

By stationarity and the symmetry of $\hL$,
\[
  \lim_{t\to\infty} \frac{1}{t}
  \avgeq{ J_{l,l+1}(t) \, J_{0,1}(t) }
  =
  2 \int_{0}^{\infty} \rmd t \,
  \bigavgeq{j(\ueps)\, \rme^{\hL \, t}\, \htau^{l}\, j(\ueps)}
  \,.
\]
Summed over $l$, this limit requires no assumption on the decay of
correlations \cite{Kipnis:1986Central}: since $\hL$ is symmetric and
nonpositive, the spectral theorem gives $C(t) =
\sum_{l}\avgeq{j\,\rme^{\hL t}\,\htau^{l} j} =
\int\rmd\mu(\lambda)\,\rme^{-\lambda t}$ with $\mu\geq0$, and monotone
convergence yields $\lim_{t\to\infty}
t^{-1}\sum_{l}\avgeq{J_{l,l+1}(t)\,J_{0,1}(t)} =
2\int\rmd\mu(\lambda)/\lambda = 2\int_{0}^{\infty}\rmd t\,C(t)$,
finite or not.

Multiplying \eqref{eq:suml2avgMM} by $\ell/(4 \, T^{2})$ and taking the
limit $t\to\infty$, we arrive at the Green--Kubo formula
\begin{equation}
  \label{eq:kappa2}
  \kappa(T) = \kappas(T) + \kappad(T)\,,
\end{equation}
with the \emph{static contribution}
\begin{align}
  \label{eq:kappas}
  \kappas(T)
  &\coloneqq
    \frac{\ell}{2\,T^{2}}\,
    \avgeq{ (\epsilon_{0}-\epsilon_{1})\, j(\ueps)}
    \,,\cr
  &=
    \frac{\ell}{2\,T^{2}}\,
    \bigavgeq{ \int \rmd\eta \,
    W_{\eta}(\epsilon_{0},\epsilon_{1}) \, \eta^{2}}
    \,,
\end{align}
where the second equality follows from detailed balance, and the
\emph{dynamic contribution}
\begin{align}
  \label{eq:kappad}
  \kappad(T)
  &\coloneqq
    -\frac{\ell}{T^{2}} \sum_{l\in\mathbb{Z}} \int_0^\infty \rmd t
    \bigavgeq{ j(\ueps)\, \rme^{\hL t}\, \htau^{l}\, j(\ueps)}
    \,,\cr
  &=
    \frac{\ell}{T^{2}} \sum_{l\in\mathbb{Z}}
    \bigavgeq{ j(\ueps)\, \hL^{-1}\, \htau^{l}\, j(\ueps)}\,,
\end{align}
where the second line stands for $-\int\rmd\mu(\lambda)/\lambda$; no
bounded inverse of $\hL$ is assumed.

The static contribution collects the equal-time terms of the
Green--Kubo formula, and the dynamic contribution the time
correlations of the current. As shown in \sref{sec:forvar}, in
a nonequilibrium steady state the static part is produced by the
local-equilibrium part of the state and the dynamic part by the
correlations created by the dynamics.

\section{Variational principle and upper bounds
  \label{sec:forvar}}

The dynamic contribution is the subject of a variational principle
due to Varadhan and Yau \cite{Varadhan:1997p282}, developed in the
context of lattice gases by Spohn \cite{Spohn:1991Large}.

\subsection{Formulation}

We introduce the scalar product
\begin{equation}
  \label{eq:scalarproduct}
  \braketH{f}{g} \coloneqq \sum_{k\in\mathbb{Z}} \Big(
  \avgeq{ f^{\star} \, \htau^{k} \, g} - \avgeq{f^{\star}} \avgeq{g}
  \Big) \, ,
\end{equation}
in terms of which the dynamic contribution \eqref{eq:kappad} reads
\begin{equation}
  \label{eq:kappad2}
  \kappad(T) = \ell\,T^{-2}\braketH{j}{\hL^{-1}\, j}\,.
\end{equation}
Since $-\hL$ is self-adjoint and non-negative, we may set $\hA \coloneqq
(-\hL)^{1/2}$ and use the identity $\braketH{g}{g} = \sup_{f} [2
\,\braketH{g}{f} - \braketH{f}{f}]$, which follows from
$\braketH{g-f}{g-f}\geq0$, with equality at $f=g$. With
$g = \hA^{-1}\, j$ and $f$ replaced by $\hA \, f$, it gives
\begin{equation}
  \label{eq:supremum}
  -\braketH{j}{\hL^{-1} \, j } =
  \sup_{f}\Big(\braketH{f}{\hL \, f} + 2 \, \braketH{ j}{ f }
  \Big) \, ,
\end{equation}
where the supremum can be restricted to real-valued functions.

By detailed balance, both terms can be written in terms of the
operator \eqref{eq:cD},
\begin{align}
  \label{eq:f-Lf}
  \braketH{ f }{ \hL \, f }
  &= -
    \frac{1}{2} \bigavgeq{\int \rmd\eta \,
    W_{\eta}(\epsilon_{0},\epsilon_{1})
    \big(
    \hD_{\eta} \, f
    \big)^{2}} ,
  \\
  \label{eq:j-f}
  2 \,\braketH{ j }{ f }
  &= - \bigavgeq{ \int \rmd\eta \,
    W_{\eta}(\epsilon_{0},\epsilon_{1}) \,
    \eta \, \hD_{\eta} \, f
    } \,.
\end{align}
To establish \eqref{eq:j-f}, note that, since $\avgeq{j} = 0$,
$\braketH{j}{f} = \sum_{k}\avgeq{j\,\htau^{k}\,f}$. Writing the current
as the first moment of the kernel and using detailed balance
\eqref{eq:detailedbalance} followed by the change of variables
$(\epsilon_{0},\epsilon_{1},\eta)\to
(\epsilon_{0}-\eta,\epsilon_{1}+\eta,-\eta)$, we have
\begin{align}
  \avgeq{ j \, \htau^{k} \, f}
  & =
    \iint \rmd \ueps \, \Peq(\ueps) \int \rmd \eta \,
    \eta \,
    W_{\eta}(\epsilon_{0},\epsilon_{1})
    \,
    f( \dots, {}_{-k}\epsilon_{0}, {}_{-k+1}\epsilon_{1}, \dots)
    \,,\cr
  & =
    -
    \iint \rmd \ueps \int \rmd \eta \,
    \Peq(\ueps)
    \, \eta \,
    W_{\eta}(\epsilon_{0},\epsilon_{1})
    \, f( \dots, {}_{-k}(\epsilon_{0} - \eta), {}_{-k+1}(\epsilon_{1} + \eta), \dots)
    \,.
\end{align}
Combining the two expressions,
\begin{equation}
  \label{eq:-2jtaukf}
  -2 \, \avgeq{ j \, \htau^{k} \, f}
  =
  \bigavgeq{\int \rmd \eta \, \eta \,
    W_{\eta}(\epsilon_{0},\epsilon_{1}) \,
    \hD_{0,1,\eta}\htau^{k} \, f }
  \,,
\end{equation}
whose sum over $k$ is equation \eqref{eq:j-f}. For equation
\eqref{eq:f-Lf}, by the commutation rule \eqref{eq:tauL}, we have
\begin{equation}
  \label{eq:qqq}
  \braketH{f}{\hL \, f} = \sum_{k,l}\big[\avgeq{f\,\hL_{l}\, \htau^{k}\,f} - 
  \avgeq{f}\avgeq{\hL_{l}\,f}\big]
  \,,
\end{equation}
where the second term vanishes. Using
detailed balance and the same change of variables on
$\avgeq{f\,\hL_{l}\,\htau^{k}\,f}$, and adding the two resulting
expressions, gives
$2\,\avgeq{f\,\hL_{l}\,\htau^{k}\,f} = -\avgeq{\int\rmd\eta\,
  W_{\eta}(\epsilon_{l},\epsilon_{l+1})\,(\hD_{l,l+1,\eta}f)\,
  \hD_{l,l+1,\eta}\htau^{k}\,f}$. Summing over $k$ and $l$ and using
translation invariance to bring each term back to the pair $(0,1)$
yields \eqref{eq:f-Lf}.

Combining
\eqref{eq:kappas}, \eqref{eq:kappad2}, \eqref{eq:supremum},
\eqref{eq:f-Lf} and \eqref{eq:j-f}, we obtain the variational formula
\begin{equation}
  \label{eq:formula}
  \kappa(T) = \frac{\ell}{2\,T^2} \, \inf_f
  \bigavgeq{ \int \rmd\eta \, W_{\eta}(\epsilon_{0},\epsilon_{1})
    \big(\eta +
    \hD_{\eta} f
    \big)^{2} } \,.
\end{equation}

The choice $f\equiv0$ gives the static contribution
\eqref{eq:kappas}. Hence $\kappad(T)\leq0$ and, since the infimum is
nonnegative, $0\leq\kappa(T)\leq\kappas(T)$; in particular,
$\kappad(T)$ is finite. Every trial function
$f$ provides an upper bound on $\kappa(T)$.
Restricting $f$ to an increasing sequence of finite-dimensional
spaces of local functions, whose union is dense in the local
functions, yields a decreasing sequence of upper bounds which
converges to $\kappa(T)$.
This convergence, like the finiteness of the dynamic
contribution, requires that the supremum of \eqref{eq:supremum} may be
restricted to local functions, for which the identities
\eqref{eq:f-Lf} and \eqref{eq:j-f} hold; this is the case if local
functions form a core of the Dirichlet form
$-\braketH{f}{\hL\,f}$, that is, if the infinite-volume dynamics is
determined by its action on them.

\subsection{Interpretation of the optimum}

The supremum of \eqref{eq:supremum} is attained at
\begin{equation}
  \label{eq:fstar}
  f_{\star} = -\hL^{-1}\,j\,.
\end{equation}
Let $F_{\star} \coloneqq \sum_{k\in\mathbb{Z}} \htau^{k}\, f_{\star}$ and
\begin{equation}
  \label{eq:Psist}
  \Psist
  \coloneqq
  \frac{\ell}{2\,T^{2}}\,(\epsilon_{1}-\epsilon_{0})
  + \frac{\ell}{T^{2}}\, F_{\star}
  \,.
\end{equation}
By \eqref{eq:kappas} and \eqref{eq:kappad},
\begin{align}
  \label{eq:kappaPsist}
  -\avgeq{j\,\Psist}
  &=
    \kappas(T) + \kappad(T)
    \,,\cr
  &=
    \kappa(T)
    \,.
\end{align}
Consider now a large system maintained in a nonequilibrium steady
state by thermostats at different temperatures at its two ends, so
that its temperature profile $T(x)$ varies slowly on the scale of a
cell. If, in the vicinity of cells $0$ and $1$, the density of this state
with respect to the equilibrium measure has $\Psist$ as its
first-order correction per unit temperature gradient,
$P_{\textsc{neq}} = \Peq\,(1 + \frac{\rmd T}{\rmd x}\,\Psist + \dots)$,
the mean current is
$\avgneq{j} = -\kappa(T)\,\frac{\rmd T}{\rmd x}$, in agreement with
Fourier's law \cite{Gaspard:2017Dynamical}.

The first term of $\Psist$ in equation \eqref{eq:Psist},
$\frac{\ell}{2\,T^{2}}(\epsilon_{1}-\epsilon_{0})$, stems from the local 
equilibrium measure associated with the profile $T(l\ell)$,
$P_{\textsc{leq}}(\ueps) = \prod_{l} p_{T(l\ell)}(\epsilon_{l})$. 
For a canonical distribution
$p_{T}(\epsilon) = C(T)\, \rho(\epsilon) \, \rme^{-\epsilon/T}$, where
$C(T)$ is the normalization constant, we have
$\partial_{T} \log p_{T}(\epsilon) = (\epsilon -
\avgeq{\epsilon})/T^{2}$, 
and, to first order in the gradient,
\[
  P_{\textsc{leq}}
  =
  \Peq\,\Big[1 + \frac{\rmd T}{\rmd x}\,
  \frac{\ell}{T^{2}}\sum_{l} l\,(\epsilon_{l}-\avgeq{\epsilon})
  + \dots\Big]
  \,.
\]
Averaged over this measure, the current retains only the term $l=1$. Since
$\avgeq{j\,(\epsilon_{0}+\epsilon_{1})} =
\avgeq{\epsilon_{1}\,\hL_{0}(\epsilon_{0}+\epsilon_{1})} = 0$, by
equations \eqref{eq:current} and \eqref{eq:fLg}, the coefficient of
this term is, by definition of the static contribution \eqref{eq:kappas},
\begin{align*}
  -\frac{\ell}{T^{2}}\,\avgeq{j\,\epsilon_{1}}
  &= -\frac{\ell}{2\,T^{2}}\,\avgeq{j\,(\epsilon_{1}-\epsilon_{0})}
  \,,\cr
  &= \kappas(T)\,.
\end{align*}
The local equilibrium thus produces the static contribution.

The second term of equation \eqref{eq:Psist},
$\ell\,T^{-2}\,F_{\star}$, is absent from the local equilibrium
measure: it describes the correlations created by the dynamics in the
steady state and produces the dynamic contribution. The optimum of
the variational principle is therefore the part of the
nonequilibrium steady state, in the limit of infinite size, that
carries the current. The kernels considered in this paper are
symmetric under the reflection of a pair of cells,
$W_{\eta}(\epsilon_{0},\epsilon_{1}) = W_{-\eta}(\epsilon_{1},\epsilon_{0})$.
The reflection $\epsilon_{l}\mapsto\epsilon_{1-l}$ then commutes with
$\hL$ and changes the sign of $j$, so that $f_{\star}$ and $F_{\star}$
are odd under it. In particular, the coefficients of the expansion of
$F_{\star}$ on products of Laguerre polynomials of $\epsilon_{0}$ and
$\epsilon_{1}$ are antisymmetric under the exchange of their indices,
and $F_{\star}$ does not contribute to symmetric two-cell observables.
The same reflection maps the steady state with gradient
$\frac{\rmd T}{\rmd x}$ onto that with gradient
$-\frac{\rmd T}{\rmd x}$ and exchanges cells $0$ and $1$. Expanded
about the temperature at the midpoint of the pair, the symmetric part
of the two-cell marginal is therefore even in the gradient and has no
correction of first order, in agreement with the analysis of the
exchange frequency in reference~\cite{Gaspard:2017Dynamical}.

\section{Complementary variational principle and lower bounds
  \label{sec:dual}}

Upper bounds cannot rule out that the dynamic contribution exactly
compensates the static one, in which case $\kappa(T)$ would vanish and
the mean square displacement of the Helfand moment would grow
sub-linearly in time\footnote{For instance as $t^{\beta}$ with
  $0<\beta<1$, or as $t/\log t$; see
  e.g. reference~\cite{Liu:2014Anomalous}.}. 
To exclude this possibility, one needs lower bounds, that is, an
expression of $\kappa(T)$ as a supremum. For lattice gases, such an
expression was obtained by Shapira \cite{Shapira:2026Thomson}; we
derive its analogue for energy exchange processes.

\subsection{Formulation}

We introduce the scalar product
\begin{equation}
  \label{eq:scalarproductdual}
  \braketC{a}{b} \coloneqq
  \bigavgeq{\int \rmd\eta \, W_{\eta}(\epsilon_{0},\epsilon_{1}) \,
    a(\ueps;\eta)\, b(\ueps;\eta)} \,,
\end{equation}
on functions $a(\ueps;\eta)$ of the configuration and of the exchange
$\eta$ between cells $0$ and $1$. Formula \eqref{eq:formula} reads
\begin{equation}
  \label{eq:formuladist}
  \kappa(T) = \frac{\ell}{2\,T^{2}}\, \inf_{f}\,
  \braketC{\eta + \hD_{\eta} \, f}{\eta + \hD_{\eta} \, f} \,.
\end{equation}
Let $\mathcal{G}$ denote the space of variations $\hD_{\eta}f$ of
local functions and $\mathcal{G}^{\perp}$ its orthogonal complement.
In the setting of lattice gases, the analogue of $\mathcal{G}^{\perp}$
is the space of flows whose divergence has vanishing norm, which is
the space over which the supremum is taken in
reference~\cite{Shapira:2026Thomson}.
For $a = \eta + \hD_{\eta}f$ and $b\in\mathcal{G}^{\perp}$, the
inequality $\braketC{a}{a} \geq 2\,\braketC{a}{b} - \braketC{b}{b}$
reduces to
$\braketC{a}{a}\geq 2\,\braketC{\eta}{b} - \braketC{b}{b}$, whose
left-hand side depends only on $f$ and right-hand side only on $b$.
Hence
\begin{equation}
  \label{eq:preformuladual}
  \kappa(T) \geq \frac{\ell}{2T^{2}}\,
  \sup_{b\in\mathcal{G}^{\perp}}
  \big(2\,\braketC{\eta}{b} - \braketC{b}{b}\big)\,.
\end{equation}
This inequality is an equality. Let $f_{\star}$, in the closure of the
local functions, achieve the infimum of \eqref{eq:formuladist}, and
$a_{\star} \coloneqq \eta + \hD_{\eta}f_{\star}$.
The vanishing of the first variation gives
$\braketC{a_{\star}}{\hD_{\eta}f} = 0$ for every $f$, so that
$a_{\star}\in\mathcal{G}^{\perp}$. Since
$\braketC{\eta}{a_{\star}} = \braketC{a_{\star}}{a_{\star}}$, the
choice $b = a_{\star}$ saturates \eqref{eq:preformuladual}. Therefore
\begin{equation}
  \label{eq:formuladual}
  \kappa(T) = \frac{\ell}{2\,T^{2}}\,
  \max_{b\in\mathcal{G}^{\perp}}
  \big(2\,\braketC{\eta}{b} - \braketC{b}{b}\big)\,.
\end{equation}

\subsection{Analogy with homogenization theory}

The pair formed by equations \eqref{eq:formuladist} and
\eqref{eq:formuladual} is classical in 
homogenization theory \cite{Jikov:1994Homogenization,
  Milton:2002Composites}; for its formulation in terms of stationary
random fields, see
reference~\cite[chapter~10]{Komorowski:2012Fluctuations}, and 
for its discrete form on electrical networks, see
reference~\cite{Doyle:1984Random}. Thus, for a periodic medium with
local conductivity $A(x)>0$ subjected to a mean field $\mathbf{e}$ of
unit amplitude, the effective conductivity is given by the Dirichlet
principle, $A_{\textsc{h}} = \inf_{u}\,
\langle A\,\lvert \mathbf{e} +\nabla u\rvert^{2}\rangle$, over periodic
functions $u$, and by the complementary Thomson principle,
$A_{\textsc{h}} = \max_{\nabla\cdot \mathbf{j} = 0}\,
(2\,\langle \mathbf{e} \cdot \mathbf{j}\rangle -
\langle\lvert \mathbf{j}\rvert^{2}/A\rangle)$, over divergence-free
currents. The simplest trial functions, $u = 0$ and a uniform current,
give the Wiener bounds
$\langle A^{-1}\rangle^{-1}\leq A_{\textsc{h}}\leq\langle A\rangle$.

In \eqref{eq:formuladist}--\eqref{eq:formuladual}, the exchange $\eta$
plays the role of the mean field, the variations $\hD_{\eta}f$ that of
the gradients and the kernel $W_{\eta}$ that of the local
conductivity; $b\in\mathcal{G}^{\perp}$ expresses that $W_{\eta}\,b$
is divergence free, in the sense made precise in
\sref{sec:admissible}. The analogue of the uniform current is
$b = \lambda\,\eta/W_{\eta}$, with $\lambda$ real, whose divergence
$\lambda\int\rmd\eta\,\eta =
\tfrac{\lambda}{2}(\epsilon_{0}^{2}-\epsilon_{1}^{2})$ telescopes. When
the equilibrium measure depends only on the total energy, this choice
in \eqref{eq:formuladual}, maximized over $\lambda$, gives the
analogue of the Reuss bound, and $f\equiv0$ in \eqref{eq:formuladist}
that of the Voigt bound. Together, they give the analogue of the
Wiener bounds \cite{Milton:2002Composites},
\begin{equation}
  \label{eq:reussvoigt}
  \frac{\ell}{2\,T^{2}}\,
  \frac{\avgeq{\int\rmd\eta\,\eta^{2}}^{2}}
  {\avgeq{\int\rmd\eta\,\eta^{2}/W_{\eta}}}
  \leq
  \kappa(T)
  \leq
  \kappas(T)
  \,.
\end{equation}

\subsection{Admissible trial functions \label{sec:admissible}}

It remains to construct functions $b\in\mathcal{G}^{\perp}$. Consider
a function $b(\ueps;\eta)$ that is antisymmetric under reversal of the
exchange,
$b(\dots,\epsilon_{0}-\eta,\epsilon_{1}+\eta,\dots;-\eta) =
-b(\ueps;\eta)$, and define its divergence
$\Div b(\ueps) \coloneqq \int\rmd\eta\,W_{\eta}(\epsilon_{0},\epsilon_{1})\,
b(\ueps;\eta)$. Detailed balance gives, for every local $f$,
\begin{equation}
  \label{eq:bDf}
  \braketC{b}{\hD_{\eta}\,f}
  =
  -2\sum_{k\in\mathbb{Z}}\avgeq{(\Div b)\;\htau^{k}f}
  \,,
\end{equation}
so that $b\in\mathcal{G}^{\perp}$ if and only if
$\braketH{\Div b}{f} = 0$ for every local $f$, that is, $\Div b$ has
zero norm in the Hilbert space $\mathcal{H}$ obtained from the local
functions with the scalar product \eqref{eq:scalarproduct}; this is
the definition of admissible flows in
reference~\cite{Shapira:2026Thomson}.
In particular, $b\in\mathcal{G}^{\perp}$ as soon as its divergence 
telescopes,
\begin{equation}
  \label{eq:telescope}
  \Div b = \chi - \htau\,\chi\,,
\end{equation}
with $\chi$ local; indeed, by translation invariance,
$\sum_{k}\avgeq{\htau\,\chi\,\htau^{k}f} =
\sum_{k}\avgeq{\chi\,\htau^{k-1}f}$. For $b = \eta$, $\Div b = j$;
condition \eqref{eq:telescope} is then the gradient condition on the
current; see \sref{sec:kmp}.
For $b$ not identically zero, so that $\braketC{b}{b}>0$, optimizing
the normalization of $b$ on the right-hand side of equation
\eqref{eq:formuladual} gives
\begin{equation}
  \label{eq:rayleighb}
  \kappa(T)
  \geq
  \frac{\ell}{2\,T^{2}}\,
  \frac{\braketC{\eta}{b}^{2}}{\braketC{b}{b}}
  \,.
\end{equation}
In particular, a single function $b$ satisfying \eqref{eq:telescope}
with $\braketC{\eta}{b}\neq0$ proves that $\kappa(T)>0$. This is the
form of the lower bound used in reference~\cite{Shapira:2026Thomson}, 
where such flows are constructed by comparison with gradient models.

An important class is given by functions $b = \hD_{0,1,\eta}\,g$, for
which $\Div b = \hL_{0}\,g$. The same steps as in the proof of
equations \eqref{eq:f-Lf} and \eqref{eq:j-f}, without the sum over
translations, give
\begin{align}
  \label{eq:dualterms1}
  \braketC{\eta}{b}
  &= \braketC{\eta}{\hD_{0,1,\eta}\, g}
  \,,
  \cr
  &= -2\,\avgeq{j\,g}\,,\\
  \label{eq:dualterms2}
  \braketC{b}{b}
  &= \braketC{\hD_{0,1,\eta}\, g}{\hD_{0,1,\eta}\, g}
  \,,
  \cr
  &= -2\,\avgeq{g\, \hL_{0}\,g}\,,
\end{align}
and condition \eqref{eq:telescope} becomes
\begin{equation}
  \label{eq:cobord}
  \hL_{0}\, g = \chi - \htau\,\chi\,.
\end{equation}
Substituting \eqref{eq:dualterms1} and \eqref{eq:dualterms2} into
\eqref{eq:formuladual}, we obtain, for every local $g$ that satisfies
this equation,
\begin{equation}
  \label{eq:formuladualg}
  \kappa(T) \geq \frac{\ell}{T^{2}}\,
  \Big(-2\,\avgeq{j\,g} + \avgeq{g\,\hL_{0}\,g}\Big)\,.
\end{equation}
Replacing $g$ by $\lambda\,g$, which preserves \eqref{eq:cobord}, and
maximizing over $\lambda$, we obtain the bound independent of the
normalization of $g$,
\begin{equation}
  \label{eq:rayleigh}
  \kappa(T) \geq \frac{\ell}{T^{2}}\,
  \frac{\avgeq{j\,g}^{2}}{-\avgeq{g\,\hL_{0}\,g}}\,.
\end{equation}
Flows $\hD_{0,1,\eta}\,g$ with $g$ satisfying \eqref{eq:cobord} are
admissible, but so are other flows. Indeed, as shown by Gao
\cite{Gao:2026Nonlinear}, for the alternating chain of 
balls and pistons \cite{Balint:2017Limiting}, flows of the form
$[H(q) - H(p)]/\max(\sqrt{p},\sqrt{q})$, for any function $H$,
with $p$ and $q$ the piston energies before and after the exchange,
have a telescoping divergence without being variations of local
functions. By contrast, for the kernel considered in
section~\ref{sec:audela}, which depends only on
$\epsilon_{0}+\epsilon_{1}$, the analogous flows are of the form
$\hD_{0,1,\eta}\,g$, with $g$ satisfying \eqref{eq:cobord}. 

\subsection{Common optimum of the two principles}

Since $\eta = \tfrac{1}{2}\,\hD_{0,1,\eta}\,(\epsilon_{1}-\epsilon_{0})$
and $\hD_{\eta}\,f_{\star} = \hD_{0,1,\eta}\,F_{\star}$, the optimal
flow is itself of the form $\hD_{0,1,\eta}\,g$,
\begin{align*}
  a_{\star}
  &=
    \hD_{0,1,\eta}\,\Big(\frac{\epsilon_{1}-\epsilon_{0}}{2} + F_{\star}\Big)
    \,,\cr
  &=
    \frac{T^{2}}{\ell}\,\hD_{0,1,\eta}\, \Psist
    \,,
\end{align*}
where the second line follows from equation \eqref{eq:Psist}.
The maximum of the right-hand side of equation \eqref{eq:formuladualg}
is therefore attained at
\begin{equation}
  \label{eq:gstar}
  g_{\star} = \frac{T^{2}}{\ell}\,\Psist\,,
\end{equation}
where, by \eqref{eq:kappaPsist}, it equals $\kappa(T)$: the two
principles share the same optimum, the current-carrying part of the
nonequilibrium steady state.

There is, however, an asymmetry between them. For every
$b\in\mathcal{G}^{\perp}$, $\braketC{\eta}{b} = \braketC{a_{\star}}{b}$,
since $\eta - a_{\star} = -\hD_{\eta}\,f_{\star}$, so that the lower
bound provided by a single flow $b$ on the right-hand side of
equation~\eqref{eq:preformuladual} can be written
\begin{equation}
  \label{eq:gapinf}
  \frac{\ell}{2\,T^{2}}
  \big(2\,\braketC{\eta}{b} - \braketC{b}{b}\big)
  =
  \kappa(T)
  - \frac{\ell}{2\,T^{2}}\,\braketC{a_{\star} - b}{a_{\star} - b}
  \,.
\end{equation}
A lower bound thus falls short of $\kappa(T)$ by the squared distance
between the flow $b$ and the optimal flow $a_{\star}$. Similarly, since
$\eta + \hD_{\eta}\,f = a_{\star} + \hD_{\eta}(f - f_{\star})$ with
$a_{\star}\in\mathcal{G}^{\perp}$,
an upper bound exceeds $\kappa(T)$ by
$\frac{\ell}{2T^{2}}\braketC{\hD_{\eta}(f - f_{\star})}{\hD_{\eta}(f -
  f_{\star})}$, because of \eqref{eq:formuladist}.
The trial functions of \eqref{eq:formula} can be taken in spaces which
exhaust the local functions, and the upper bounds converge. The lower
bounds converge only if $a_{\star}$ can be approximated by flows
$\hD_{0,1,\eta}\,g$ with $g$ local and satisfying \eqref{eq:cobord}. This
is not guaranteed a priori: $g_{\star}$ is not local, since $F_{\star}$
involves the whole lattice; it satisfies \eqref{eq:cobord} only in the
sense that the sum of the translates of $\hL_{0}\,g_{\star}$ vanishes.
The lower bounds are rigorous, but their convergence to $\kappa(T)$ is
not ensured.

\section{Computation of the bounds
  \label{sec:bornes}}

\subsection{Upper bounds \label{sec:bornessup}}

In practice, the infimum \eqref{eq:formula} is evaluated over
polynomials of $r$ consecutive variables and of total degree at most
$s$,
\begin{align}
  \label{eq:fpoly}
  f(\epsilon_{1},\dots,\epsilon_{r})
  &=
    \sum_{n_{1}+\dots+n_{r}\leq s}
    \gammars{r,\,s}_{\un_{r}}\,
    P_{\un_{r}}(\ueps_r)\,,\cr
  P_{\un_{r}}(\ueps_r)
  &\coloneqq
    P_{n_{1}}(\epsilon_{1})\cdots
    P_{n_{r}}(\epsilon_{r})\,,
\end{align}
where the $P_{n}$ are polynomials of degree $n$,
$\un_{r} = (n_{1},\dots,n_{r})$, and the $\gammars{r,\,s}_{\un_{r}}$ are
real coefficients. The variational problem reduces to the
minimization of a quadratic form,
\begin{equation}
  \label{eq:quadraticform}
  \kappa(T) \leq \kappas(T) + \frac{\ell}{T^{2}}\,
  \Big(\Gamma^{\dagger}\,\sfQ\,\Gamma
  - 2\,\Gamma^{\dagger}\,\sfR\Big)\,,
\end{equation}
where $\Gamma$ is the vector of coefficients
$\gammars{r,\,s}_{\un_{r}}$, $\sfR$ has components 
$\mathsf{r}_{\un_{r}} \coloneqq \braketH{j}{P_{\un_{r}}}$, and $\sfQ$ is the
positive semi-definite symmetric matrix with elements
$\sfq_{\un_{r},\, \un'_{r}} \coloneqq -\braketH{P_{\un_{r}}}{\hL\,P_{\un'_{r}}}$.
The minimum, attained at $\Gamma_{\star} = \sfQ^{-1}\,\sfR$, gives
\begin{equation}
  \label{eq:minquadraticform}
  \kappa(T) \leq \kappas(T) - \frac{\ell}{T^{2}}\,
  \sfR^{\dagger}\,\sfQ^{-1}\,\sfR\,.
\end{equation}
For $r$ and $s$ of order $10$, the number of coefficients exceeds a
thousand, and one solves $\sfQ\,\Gamma_{\star} = \sfR$ numerically,
e.g.\ by a Cholesky factorization. This matrix has null vectors: any
combination $f$ with $\hD_{\eta}f = 0$, such as the 
same function placed at different positions, is a null vector. One
must therefore reduce the quadratic form using the symmetries of the
problem, or use a method that tolerates a semi-definite matrix. The
system remains consistent: if $\sfQ\,v = 0$, then $\hD_{\eta}f=0$ for
the corresponding combination, so that $\sfR^{\dagger} v = 0$ by
\eqref{eq:j-f}, and $\sfR^{\dagger}\Gamma_{\star}$ does not depend on
the solution chosen.

\subsection{Lower bounds \label{sec:bornesinf}}

Let $g_{1},\dots,g_{n}$ be local functions each satisfying
\eqref{eq:cobord}. By linearity, so does every combination
$g = \sum_{i}\widetilde{\gamma}_{i}\,g_{i}$, for which
\eqref{eq:formuladualg} gives
\begin{equation}
  \label{eq:dualquadraticform}
  \kappa(T) \geq \frac{\ell}{T^{2}}\,
  \Big(-2\,\widetilde{\Gamma}^{\dagger}\,\tsfR
  - \widetilde{\Gamma}^{\dagger}\, \tsfQ\,\widetilde{\Gamma}\Big)\,,
\end{equation}
with $\tsfr_{i} \coloneqq \avgeq{j\,g_{i}}$ the elements of the vector $\tsfR$ and
$\tsfq_{ij} \coloneqq -\avgeq{g_{i}\,\hL_{0}\,g_{j}}$ the elements of the
matrix $\tsfQ$. The maximum over the coefficients, attained at
$\widetilde{\Gamma}_{\star} =  -\tsfQ^{-1}\tsfR$, gives
\begin{equation}
  \label{eq:maxquadraticform}
  \kappa(T) \geq \frac{\ell}{T^{2}}\,
  \tsfR^{\dagger}\, \tsfQ^{-1}\,
  \tsfR\,.
\end{equation}
Up to a sign, this is the algebra of equations
\eqref{eq:quadraticform}--\eqref{eq:minquadraticform}. The 
only difference is that condition \eqref{eq:cobord} imposes linear
constraints on the coefficients of the polynomial trial functions,
which must be solved exactly before the maximization.

\section{The Kipnis--Marchioro--Presutti gradient model
  \label{sec:kmp}}

In the KMP model \cite{Kipnis:1982Heat}, each pair of neighbouring
cells is endowed with an exponential clock of rate $\nu$, independent
of the energies. When the clock of the pair $(l,l+1)$ rings, the total
energy $\epsilon_{l}+\epsilon_{l+1}$ is redistributed uniformly between
the two cells. This amounts to an instantaneous thermalization of a
pair of cells with two quadratic degrees of freedom each, and the
equilibrium single-cell distribution is exponential,
$p_{T}(\epsilon) = T^{-1}\rme^{-\epsilon/T}$.
Kipnis, Marchioro and Presutti established Fourier's law for this model
by means of a duality with a system of random walkers absorbed at the
boundaries \cite{Kipnis:1982Heat}; see also
reference~\cite[section~8.3]{Giardina:2025Duality}. Fourier's law can
also be obtained without duality, by constructing the nonequilibrium
stationary state directly \cite{Gilbert:2017heat}. The model has
become a reference for the study of nonequilibrium steady states, their
long-range correlations and large deviations 
\cite{Bertini:2005Large}. Its kernel is \cite{Gilbert:2017heat}
\begin{equation}
  \label{eq:kmpkernel}
  W_{\eta}(\epsilon_{0}, \epsilon_{1}) =
  \frac{\nu}{\epsilon_{0} + \epsilon_{1}}
  \,,
  \qquad
  -\epsilon_{1} \leq \eta \leq \epsilon_{0}\,,
\end{equation}
and $0$ otherwise. It satisfies detailed balance
\eqref{eq:detailedbalance} with respect to the product of
exponential distributions, and its current is of gradient form,
\begin{align*}
  j(\ueps)
  &= \frac{\nu}{2}\,(\epsilon_{0}-\epsilon_{1})
    \,,\cr
  &= \chi(\ueps) - \htau\,\chi(\ueps)\,,
\end{align*}
with $\chi(\ueps) \coloneqq \frac{1}{2}\,\nu\, \epsilon_{0}$.

\subsection{Upper bound}

By translation invariance of the scalar
product \eqref{eq:scalarproduct}, $\braketH{j}{f} = \braketH{\chi}{f} -
\braketH{\htau\,\chi}{f} = 0$ for every local $f$. Hence $\sfR=0$, the
infimum of \eqref{eq:formula} is attained at $f\equiv0$, and
\begin{align*}
  \kappa(T)
  &= \kappas(T)\,,\cr
  &= \frac{\nu\,\ell}{2}\,.
\end{align*}

\subsection{Lower bound}

The function $g = \epsilon_{1}$ satisfies
$\hL_{0}\,g = j = \chi - \htau\,\chi$, which is of the form
\eqref{eq:cobord}. Since $-\avgeq{j\,g} = -\avgeq{g\,\hL_{0}\,g} =
\nu\,T^{2}/2$, equation~\eqref{eq:rayleigh} gives $\kappa(T)\geq
\nu\ell/2$. The lower and upper bounds coincide with the simplest
trial functions, $f\equiv0$ and $b = \hD_{0,1,\eta}\,\epsilon_{1} =
\eta$. For lattice gases, this coincidence was noted in
reference~\cite{Shapira:2026Thomson}, and it characterizes gradient
models \cite{Sasada:2018Green}.
The choice of $g$ is optimal: $F_{\star}=0$ and
equation~\eqref{eq:gstar} reduces to
$g_{\star} = \tfrac{1}{2}(\epsilon_{1}-\epsilon_{0})$, which differs
from $\epsilon_{1}$ by the exchange-invariant function
$-\tfrac{1}{2}(\epsilon_{0}+\epsilon_{1})$.

\subsection{Fourier's law}

In a nonequilibrium steady state, the
current being linear in the energies, its average involves only the
local temperatures, $\avgneq{\epsilon_{l}} = T(l\,\ell)$, and
$\avgneq{j} = \frac{\nu}{2}[T(0) - T(\ell)] \simeq
-\frac{\nu\,\ell}{2}\frac{\rmd T}{\rmd x}$, without any assumption on
the correlations of the steady state, which are constructed explicitly
in reference~\cite{Gilbert:2017heat}. These
correlations, although present at long range in finite systems, do
not carry current: $F_{\star}=0$.

For a non-gradient model, the current is not of the form
$\chi - \htau\,\chi$, $\sfR\neq0$, the dynamic contribution does not
vanish, and $g = \epsilon_{1}$ no longer satisfies
\eqref{eq:cobord}. We now turn to such a model.

\section{A non-gradient model \label{sec:audela}}

The rate of the KMP model does not depend on the energies of the
cells involved in an exchange. From a kinetic point of view, it is
natural for the frequency of exchanges to grow as the square root of
the energies, in the manner of a velocity. We thus consider the
kernel%
\footnote{Preliminary results on this model were presented in
  \cite{Gilbert:2016ESI}, including a numerical estimate of the
  dynamic contribution to the thermal conductivity based on the
  computation of upper bounds by the method of
  \sref{sec:kmpikappadsup}.} 
\begin{equation}
  \label{eq:kmpikernel}
  W_{\eta}(\epsilon_{0}, \epsilon_{1})
  =
  \frac{4\,\nu}{3\,\sqrt{\pi}}
  \frac{1}{\sqrt{\epsilon_{0} + \epsilon_{1}}}
  \,,
  \qquad
  -\epsilon_{1} \leq \eta \leq \epsilon_{0}\,,
\end{equation}
and $0$ otherwise, with $\nu>0$ an inverse time scale.
As in the KMP model, \sref{sec:kmp}, the kernel satisfies detailed
balance \eqref{eq:detailedbalance} with respect to the product of
exponential distributions, so that the equilibrium single-cell
distribution is $p_{T}(\epsilon) = T^{-1}\rme^{-\epsilon/T}$.

The exchange frequency is 
\begin{align}
  \label{eq:kmpifrequence}
  \phi(\ueps)
  &\coloneqq
    \int_{-\epsilon_{1}}^{\epsilon_{0}} \rmd \eta \,
    W_{\eta}(\epsilon_{0},\, \epsilon_{1})
    \,,\cr
  &=
    \frac{4 \, \nu}{3\,\sqrt{\pi}}\,
    \sqrt{\epsilon_{0} + \epsilon_{1}}
    \,,
\end{align}
normalized so that $\avgeq{\phi} = \nu\,\sqrt{T}$. Unlike the constant
frequency of the KMP model, this frequency vanishes as
$\epsilon_{0} + \epsilon_{1} \to 0$. 
However, as in the KMP model, the post-exchange energy 
$\epsilon_{0}-\eta$ is uniformly distributed on
$(0,\epsilon_{0}+\epsilon_{1})$, and the kernel depends on the energies
only through their sum, a property which is decisive for the
construction of lower bounds. In what follows, we use units such that
$\nu \equiv \ell \equiv T \equiv 1$.

\subsection{Static contribution \label{sec:kmpikappas}}

The first moment of the kernel gives the current,
\begin{align}
  \label{eq:kmpicourant}
  j(\ueps)
  &=
    \int_{-\epsilon_{1}}^{\epsilon_{0}} \rmd \eta \, \eta \,
    W_{\eta}(\epsilon_{0},\, \epsilon_{1})
    \,,\cr
  &=
    \frac{2 \, \nu}{3\,\sqrt{\pi}}
    (\epsilon_{0} - \epsilon_{1}) \,
    \sqrt{\epsilon_{0} + \epsilon_{1}}
    \,,
\end{align}
which is not of gradient form. 
By equation~\eqref{eq:kappas}, either this moment or
the second one,
\begin{equation}
  \label{eq:kmpieta2}
  \int_{-\epsilon_{1}}^{\epsilon_{0}} \rmd \eta \, \eta^{2} \,
  W_{\eta}(\epsilon_{0},\, \epsilon_{1})
  =
  \frac{4 \, \nu}{9\sqrt{\pi}}
  \frac{\epsilon_{0}^{3} + \epsilon_{1}^{3}}
  {\sqrt{\epsilon_{0} + \epsilon_{1}}}
  \,,
\end{equation}
yields the static contribution to the thermal conductivity,
\begin{equation}
  \label{eq:kmpikappas}
  \kappas(T) = \frac{35}{48}\,\nu \, \ell \, \sqrt{T}\,.
\end{equation}

\subsection{Upper bounds on the dynamic contribution
  \label{sec:kmpikappadsup}}

Referring to \sref{sec:bornessup}, we take for $P_{n}$ the Laguerre
polynomials
\begin{equation}
  \label{eq:laguerrel}
  L_{n}(x) \coloneqq \sum_{k=0}^{n}
  \binom{n}{k}\frac{(-1)^{k}}{k!}\,x^{k}\,,
\end{equation}
orthonormal with respect to
the exponential distribution, and write the trial functions as
\begin{equation}
  \label{eq:fLaguerre}
  f^{(r,s)} (\epsilon_{1},\,\dots,\,\epsilon_{r})
  =
  \sum_{n_{1}+\dots+n_{r}\leq s}
  \gammars{r,\,s}_{n_{1},\,\dots,\,n_{r}}\,
  L_{n_{1}}(\epsilon_{1})\cdots L_{n_{r}}(\epsilon_{r})
  \,.
\end{equation}
Each pair $(r,s)$ gives an exact, rational, upper bound
$\kappad(1)\leq\kappad^{(r,s)}$, and the bounds decrease with $r$ and
$s$ since the spaces of trial functions are nested.

Two properties simplify the computation. First, because of the sum
over translations in \eqref{eq:cD}, a function of $k<r$ consecutive
variables contributes in the same way whatever its position. Given a
sequence $\un_{k}$ whose first and last indices are nonzero, the
corresponding coefficient can be distributed equally among the
$r-k+1$ possible positions,
\begin{equation}
  \label{eq:gammacompact}
  \gammars{r,\,s}_{\underline{0}_{i},\,\un_{k},\,\underline{0}_{r-k-i}}
  =
  \frac{1}{r-k+1}\,\gammars{r,\,s}_{\un_{k}}
  \,,
  \qquad
  i = 0,\dots,r-k
  \,.
\end{equation}
Second, the optimal coefficients are antisymmetric under inversion of
their indices,
$\gammars{r,\,s}_{n_{1},\,\dots,\,n_{r}} =
-\gammars{r,\,s}_{n_{r},\,\dots,\,n_{1}}$. As for $F_{\star}$, this
follows from the reflection symmetry of the kernel: the reflection
maps the space of trial functions \eqref{eq:fLaguerre} onto itself, up
to a translation, which does not affect \eqref{eq:cD}; it leaves the
quadratic term of \eqref{eq:quadraticform} invariant and changes the
sign of its linear term. Coefficients with symmetric index sequences
therefore vanish, and the first nontrivial contribution comes from
$\gammars{2,\,3}_{1,2} = -\gammars{2,\,3}_{2,1}$.

For $r=2$, the operator \eqref{eq:cD} acting on \eqref{eq:fLaguerre}
gives
\begin{multline}
  \label{eq:kmpiSDtaufr2s3}
  \hD_{\eta} f^{(2,s)}(\ueps)
  =
  \sum_{m+n \leq s}
  \gammars{2,s}_{m,\,n}
  \big\{
  L_{m}(\epsilon_{-1})
  [L_{n}(\epsilon_{0} - \eta) - L_{n}(\epsilon_{0})]
  \\
  +
  L_{m}(\epsilon_{0} - \eta) \, L_{n}(\epsilon_{1} + \eta)
  - L_{m}(\epsilon_{0})\, L_{n}(\epsilon_{1})
  +
  L_{n}(\epsilon_{2})
  [L_{m}(\epsilon_{1} + \eta) - L_{m}(\epsilon_{1})]
  \big\}\,,
\end{multline}
and the bound \eqref{eq:quadraticform} reads
\begin{equation}
  \label{eq:kappadbound}
  \kappad(1)
  \leq
  \bigavgeq{
    \int \rmd \eta \, \eta \,
    W_{\eta}\,
    \hD_{\eta} f^{(2,s)}
  }
  +
  \frac{1}{2}\bigavgeq{
    \int \rmd \eta \,
    W_{\eta}\,
    \big(
      \hD_{\eta} f^{(2,s)}
    \big)^{2}
  }
  \,.
\end{equation}
All averages reduce to the coefficients
\begin{multline}
  \label{eq:kmpiAmnpqdef}
  A_{m,n,p,q}
  \coloneqq
  \iint_{0}^{\infty} \rmd \epsilon_{0}\,\rmd \epsilon_{1} \,
  \rme^{-\epsilon_{0} - \epsilon_{1}}
  \int_{-\epsilon_{1}}^{\epsilon_{0}} \rmd \eta \,
  W_{\eta}(\epsilon_{0},\, \epsilon_{1})  \,
  \big[ L_{m} (\epsilon_{0} - \eta) \, L_{n}(\epsilon_{1}+\eta)
  -L_{m} (\epsilon_{0}) \, L_{n}(\epsilon_{1})\big]
  \\
  \times
  \big[ L_{p} (\epsilon_{0} - \eta) \, L_{q}(\epsilon_{1}+\eta)
  -L_{p} (\epsilon_{0}) \, L_{q}(\epsilon_{1})\big]
  \,,
\end{multline}
whose closed form is
\begin{multline}
  \label{eq:kmpiAmnpq}
  A_{m,n,p,q}
  =
  \frac{2}{3}
  \sum_{i=0}^{m}
  \sum_{j=0}^{n}
  \sum_{k=0}^{p}
  \sum_{l=0}^{q}
  \binom{m}{i}
  \binom{n}{j}
  \binom{p}{k}
  \binom{q}{l}
  (-2)^{-(i+j+k+l)}
  \frac{(2(i+j+k+l)+3)!!}
  {i!\,j!\,k!\,l!}
  \\
  \times
  \left[
    \frac{(i+k)!\,(j+l)!}{(i + j + k + l + 1)!}
    -
    \frac{i!\,j!\,k!\,l!}{(i + j + 1)!\,(k + l+1)!}
  \right]
  \,.
\end{multline}

Since $\eta = L_{1}(\epsilon_{0}-\eta)L_{0}(\epsilon_{1}+\eta) -
L_{1}(\epsilon_{0})L_{0}(\epsilon_{1})$, the linear term of
\eqref{eq:kappadbound} involves $A_{m,n,1,0}$, and
$A_{1,0,1,0} = 35/24$ is twice the static contribution. By
orthogonality, the contributions with $m=0$ or $n=0$ cancel through
the antisymmetry $A_{0,m,1,0} + A_{m,0,1,0}=0$. Since moreover
$A_{1,1,1,0} = 0$ and $A_{1,2,1,0} = -A_{2,1,1,0} = 7/384$, the linear
term for $s=3$ is
$\tfrac{7}{192}\gammars{2,3}_{1,2}$, consistent with the antisymmetry
of the optimal coefficients. The quadratic term reduces to
$\tfrac{12221}{1536}\,(\gammars{2,3}_{1,2})^{2}$, so that the minimum is
attained at $\gammars{2,3}_{1,2} = -28/12221$. For $s=4$, the quadratic
form
\[
  \frac{7}{192}\, \gammars{2,4}_{1,\,2}
  +
  \frac{7}{384}\,\gammars{2,4}_{1,\,3}
  +
  \frac{12221}{1536}\,\big(\gammars{2,4}_{1,\,2}\big)^{2}
  -
  \frac{4391}{1536}\,\gammars{2,4}_{1,\,2}\,
  \gammars{2,4}_{1,\,3}
  +
  \frac{9213}{1024}\,\big(\gammars{2,4}_{1,\,3}\big)^{2}
\]
is minimal at $\gammars{2,4}_{1,2} = -1670732/656271557$ and
$\gammars{2,4}_{1,3} = -930272/656271557$. The two minima give
\begin{align}
  \label{eq:kmpikappa23}
  \kappad^{(2,3)}
  &= -\frac{49}{1173216}
    \simeq -0.0000417655\,,\cr
  \kappad^{(2,4)}
  &= -\frac{1245923}{21000689824}
    \simeq -0.0000593277\,.
\end{align}

The optimal coefficients have a direct interpretation. As shown in
section~\ref{sec:dual}, an upper bound exceeds $\kappa(T)$ by the
squared distance between $\hD_{\eta}f$ and $\hD_{\eta}f_{\star}$, so
that
\begin{equation}
  \label{eq:kappadrsdist}
  \kappad^{(r,s)}
  =
  \kappad(1)
  + \frac{1}{2}\,\min_{f^{(r,s)}}
  \bigavgeq{\int\rmd\eta\,W_{\eta}\,
    \big[\hD_{\eta}\,(f^{(r,s)} - f_{\star})\big]^{2}}
  \,,
\end{equation}
so that the gap between $\kappad^{(r,s)}$ and $\kappad(1)$ measures the
distance between $\hD_{\eta}f_{\star}$ and the space of variations
$\hD_{\eta}f^{(r,s)}$. With the distribution \eqref{eq:gammacompact},
the coefficient of $L_{n_{0}}(\epsilon_{0})L_{n_{1}}(\epsilon_{1})$ in
$\sum_{k}\htau^{k}f^{(r,s)}$ is precisely $\gammars{r,\,s}_{n_{0},n_{1}}$.
As $r,s\to\infty$, the optimal coefficients therefore approach those
of the two-cell term of $F_{\star}$, that is, of the current-carrying
part of the steady state. Moreover, the stationarity condition gives
$\kappad^{(r,s)} = -\braketH{j}{f^{(r,s)}}$, in which only two-cell
terms contribute,
\[
  \kappad^{(r,s)}
  =
  \frac{7}{384}\,\gammars{r,\,s}_{1,\,2}
  + \frac{7}{768}\,\gammars{r,\,s}_{1,\,3}
  + \frac{5}{3072}\,\gammars{r,\,s}_{2,\,3}
  + \frac{5}{1024}\,\gammars{r,\,s}_{1,\,4}
  + \dots
  \,,
\]
and, in the limit, $\kappad(1) = -\avgeq{j\,F_{\star}}$. This relation
makes it possible to evaluate the contribution of each coefficient to
the conductivity \cite{Gaspard:2017Dynamical}.

\begin{table}[h]
  \centering
  \begin{tabular}{||c|c|c||c|c|c||c|c|c||}
    \hline
    $r$ & $s$ & $\kappad^{(r,s)}$ & $r$ & $s$ & $\kappad^{(r,s)} $ & $r$ & $s$ & $\kappad^{(r,s)}$
    \\
    \hline
    2 & 3 & -0.0000417655 & 2 & 4 & -0.0000593277 & 2& 5 &-0.0000669163
    \\
    2 & 6 & -0.0000704812 & 2 & 7 & -0.0000722906 & 2 & 8 &-0.0000732711
    \\
    3 & 3 & -0.0000469832 & 3 & 4 & -0.0000667210 & 3 & 5 & -0.0000752541
    \\
    3 & 6 & -0.0000792676 & 3 & 7 & -0.0000813083 & 3 &8 & -0.0000824162
    \\
    4 & 3 & -0.0000480649 & 4 & 4 & -0.0000682433 & 4 & 5 & -0.0000769653
    \\
    4 & 6 & -0.0000810682 & 4 & 7 & -0.0000831548 & 4 & 8 & -0.0000842881
    \\
    \hline
  \end{tabular}
  \caption{Upper bounds, $\kappad(1) \leq \kappad^{(r,s)}$, on the dynamic
    contribution to the thermal conductivity of the non-gradient model
    \eqref{eq:kmpikernel}, obtained with polynomial trial functions
    \eqref{eq:fLaguerre} of $r = 2$, $3$ or $4$ variables and total
    degree $s=3,\dots,8$. Each bound is a rational number, given here
    by its decimal approximation.}
  \label{tab:kmpi}
\end{table}

\begin{figure}[hbt]
  \centering
  \includegraphics[width=.6\textwidth]{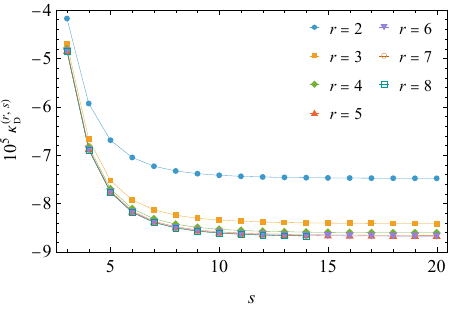}
  \caption{Upper bounds $\kappad^{(r,s)}$ on the dynamic contribution
    to the thermal conductivity of the non-gradient model
    \eqref{eq:kmpikernel}, obtained with polynomial trial functions
    \eqref{eq:fLaguerre} of $r = 2,\ldots,8$ variables and total
    degree $s=3,\dots,20$ ($s\leq14$ for $r=7$ and $8$), in units
    $\nu \equiv \ell \equiv T \equiv 1$.}
  \label{fig:kmpikappars}
\end{figure}

The bounds obtained for $r=2,\dots,8$ and $s\leq20$ ($s\leq14$ for
$r=7$ and $8$) are shown in \fref{fig:kmpikappars} and, for $r\leq4$
and $s\leq8$, in table~\ref{tab:kmpi}. The best of them is
$\kappad^{(6,20)}\simeq -0.0000867666$. The convergence in $r$ is
much faster than in $s$: at fixed degree, the bounds for $r=7$ and
$r=8$ differ by less than $10^{-7}$. The convergence in $s$ is slow:
for $r=6$, the bound still decreases by $2.5\times10^{-9}$ from
$s=18$ to $s=20$. We extrapolate first in $r$, then in $s$, with a
fit of the form $\kappad^{(\infty,s)} = \kappad(1) + b\, s^{-c}$.
Retaining the degrees $s\geq5$ or $s\geq8$, the fitted exponent is
$c\simeq3.3$ or $3.8$, and $\kappad(1)\simeq-0.00008704$ or
$-0.00008697$. Since these estimates increase as the smallest degrees
are discarded, we retain the first as a lower estimate and the bound
$\kappad^{(6,20)}$ as an upper bound,
\begin{equation}
  \label{eq:kappadinfest}
  -0.00008704 < \kappad(1) < -0.00008676
  \,.
\end{equation}
This slow convergence is to be expected, since the current
\eqref{eq:kmpicourant} involves $\sqrt{\epsilon_{0}+\epsilon_{1}}$,
which polynomials approximate only with an error decreasing as a
power of the degree.

For two-cell trial functions, adding half-integer powers of the
energies to the polynomials \eqref{eq:fLaguerre} accelerates the
convergence considerably: for $s=6$, the distance of the upper bound
to its limit as $s\to\infty$ drops from $4\times10^{-6}$ to
$1.5\times10^{-9}$.

\subsection{Lower bounds on the dynamic contribution
  \label{sec:kmpikappadinf}}

Referring to \sref{sec:bornesinf}, the trial functions $g$ must
satisfy the constraint \eqref{eq:cobord}. To construct such functions,
let $\hR_{0,1}$ denote the average over the uniform redistribution of
$\epsilon_{0}+\epsilon_{1}$, the other energies being fixed,
\begin{equation}
  \label{eq:R01f}
  \hR_{0,1}\, f(\ueps)
  \coloneqq
  \frac{1}{\epsilon_{0}+\epsilon_{1}}\int_{0}^{\epsilon_{0}+\epsilon_{1}}
  \rmd x\,
  f(\dots,\epsilon_{-1},x, \epsilon_{0}+\epsilon_{1}-x,\epsilon_{2},\dots)
  \,,
\end{equation}
so that
\begin{equation}
  \label{eq:kmpiL0}
  \hL_{0}\, g
  =
  \frac{4\,\nu}{3\,\sqrt{\pi}}\,
  \sqrt{\epsilon_{0}+\epsilon_{1}}\,
  \big(\hR_{0,1}\,g - g\big)
  \,.
\end{equation}

\paragraph{Two-cell trial functions.} For any function $H$ of one
variable, the function
\begin{equation}
  \label{eq:kmpigH}
  g_{H}(\ueps)
  \coloneqq
  \frac{H(\epsilon_{0}) - H(\epsilon_{1})}
  {\sqrt{\epsilon_{0}+\epsilon_{1}}}
\end{equation}
satisfies $\hR_{0,1}\,g_{H} = 0$ by antisymmetry of its numerator, hence
$\hL_{0}\,g_{H} = \chi - \htau\,\chi$ with
$\chi = -\frac{4\nu}{3\sqrt{\pi}}H(\epsilon_{0})$ and each $g_{H}$
satisfies \eqref{eq:cobord}. For $H = L_{1}$, that is,
$g_{1} = [L_{1}(\epsilon_{0})-L_{1}(\epsilon_{1})]/\sqrt{\epsilon_{0}+\epsilon_{1}}$,
one finds $\avgeq{j\,g_{1}} = -\frac{4}{3\sqrt{\pi}}$ and
$-\avgeq{g_{1}\hL_{0}g_{1}} = \frac{5}{6}$, using that, at fixed sum,
$\epsilon_{0}$ is uniform on $(0,\epsilon_{0}+\epsilon_{1})$ and that
the sum has a Gamma distribution of shape $2$. The bound
\eqref{eq:rayleigh} gives
\begin{equation}
  \label{eq:kmpibinf1}
  \kappa(1) \geq \frac{32}{15\,\pi}
  \,,
\end{equation}
that is, $0.679061$. The corresponding bound on the dynamic
contribution is $\kappad(1)\geq\tkappad^{(1,1)}$, with
\begin{equation}
  \tkappad^{(1,1)}
  = \frac{32}{15\,\pi} - \frac{35}{48}\,,
\end{equation}
which is approximately $-0.0501$.
Crude as it is, this bound is strictly greater than $-\kappas(1)$,
which proves that the conductivity is strictly positive, and that the
static and dynamic contributions do not compensate. This is consistent
with the spectral gap of order $N^{-2}$ obtained in
reference~\cite{Sasada:2015Gap} for a class of energy exchange models
whose rate is not bounded away from zero, which includes
\eqref{eq:kmpikernel}, although a spectral gap alone does not imply
that the conductivity is positive. 

Expanding $H = \sum_{n=1}^{s}\widetilde{\gamma}_{n} \, L_{n}$, the
functions
$g_{n} \coloneqq [L_{n}(\epsilon_{0}) - L_{n}(\epsilon_{1})]/
\sqrt{\epsilon_{0}+\epsilon_{1}}$ give
$\tsfr_{n} = -\frac{4}{3\sqrt{\pi}}\,\deltak_{n,1}$, so that only $g_{1}$
couples to the current, and
$\tsfq_{m,n} = \widetilde{A}_{m,0,n,0} - \widetilde{A}_{m,0,0,n}$,
with the coefficients $\widetilde{A}$ defined in the same
way as the coefficients $A$ used in
section~\ref{sec:kmpikappadsup}, with the integrand on the right-hand
side of equation \eqref{eq:kmpiAmnpqdef} divided by
$\epsilon_{0}+\epsilon_{1}$; their closed form is obtained from
equation \eqref{eq:kmpiAmnpq} by replacing the prefactor $2/3$ by
$4/3$ and $(2(i+j+k+l)+3)!!$ by $(2(i+j+k+l)+1)!!$. 
Bound \eqref{eq:maxquadraticform} reduces to
$\kappa(1) \geq \frac{16}{9\pi}(\tsfQ^{-1})_{11}$. For $s=2$,
\begin{equation}
  \tsfQ
  =
    \begin{pmatrix}
      \tfrac{5}{6} & \tfrac{5}{24} \\[2pt]
      \tfrac{5}{24} & \tfrac{25}{32}
    \end{pmatrix}
    \qquad
    \text{and}
    \qquad
  \tsfQ^{-1}
  =
    \begin{pmatrix}
      \tfrac{9}{7} & -\tfrac{12}{35} \\[2pt]
      -\tfrac{12}{35} & \tfrac{48}{35}
    \end{pmatrix}
    \,,
\end{equation}
hence $\kappa(1) \geq 16/(7\pi)$ and
$\tkappad^{(1,2)} = \frac{16}{7\pi} - \frac{35}{48} \simeq -0.00160$. For
comparison, the analogue of the Wiener bounds \eqref{eq:reussvoigt}
gives $2048/(945\pi)\leq\kappa(1)\leq 35/48$, i.e.\
$-0.0393 \leq \kappad(1) \leq 0$; the lower bound corresponds to
$H(\epsilon) = \epsilon^{2}$, a particular combination of $g_{1}$ and
$g_{2}$, which explains why it is weaker than $16/(7\pi)$. As $s$
increases, the bounds $\tkappad^{(1,s)}$ saturate rapidly; see
table~\ref{tab:kmpidualr1}. A fit 
$\tkappad^{(1,s)} = \tkappad^{(1,\infty)} + b_{1}\,s^{-c}$ gives
$c\simeq 4.2$ and $\tkappad^{(1,\infty)} \simeq -0.000155$.

\begin{table}[tbh]
  \centering
  \begin{tabular}{||c|c||c|c||c|c||}
    \hline
    $s$ & $\tkappad^{(1,s)}$ & $s$ & $\tkappad^{(1,s)}$ & $s$ & $\tkappad^{(1,s)}$
    \\
    \hline
    1 & -0.0501055761 & 2 & -0.0016012125 & 3 & -0.0003702861
    \\
    4 & -0.0002129022 & 5 & -0.0001764398 & 6 & -0.0001647333
    \\
    7 & -0.0001601053 & 8 & -0.0001579914 & 9 & -0.0001569179
    \\
    10 & -0.0001563267 & 11 & -0.0001559797 & 12 & -0.0001557653
    \\
    \hline
  \end{tabular}
  \caption{Lower bounds, $\tkappad^{(1,s)} \leq \kappad(1)$, on the dynamic
    contribution for the model \eqref{eq:kmpikernel}, obtained with the
    two-cell functions $g_{H}$ \eqref{eq:kmpigH}, $H$ a polynomial of
    degree $s$. All bounds are rational multiples of $1/\pi$.}
  \label{tab:kmpidualr1}
\end{table}

This saturation has a simple origin. Condition \eqref{eq:cobord}
determines the variation $\hD_{0,1,\eta}\,g$, and hence the bound,
entirely from $\psi \coloneqq \chi - \htau\,\chi$. Since $\hR_{0,1}$
annihilates the right-hand side of \eqref{eq:kmpiL0}, $\psi$ must
satisfy 
\begin{equation}
  \label{eq:kmpiRpsi}
  \hR_{0,1}\,\psi = 0
  \,.
\end{equation}
Conversely, for any such $\psi$, the function
\begin{equation}
  \label{eq:gpsi}
  g
  =
  -\frac{3\,\sqrt{\pi}}{4\,\nu}\,
  \frac{\psi}{\sqrt{\epsilon_{0}+\epsilon_{1}}}
\end{equation}
satisfies \eqref{eq:cobord}, and any other solution differs from it by
an exchange-invariant function. Since
$\avgeq{(\epsilon_{0}+\epsilon_{1})\,\psi}=0$, the bound becomes
\begin{equation}
  \label{eq:dualpsi}
  \kappa(1)
  \geq
  \frac{4}{3\,\sqrt{\pi}}\,
  \frac{\avgeq{\epsilon_{0}\,\psi}^{2}}
  {\avgeq{\psi^{2}/\sqrt{\epsilon_{0}+\epsilon_{1}}}}
  \,.
\end{equation}
When $\chi$ depends on one or two consecutive sites only, the
constraint \eqref{eq:kmpiRpsi} forces $\chi = H(\epsilon_{0})$. For
instance, for $\chi = \chi(\epsilon_{0},\epsilon_{1})$, $\hR_{0,1}\chi$
depends only on $\epsilon_{0}+\epsilon_{1}$, whereas
$\hR_{0,1}\htau\,\chi = (\epsilon_{0}+\epsilon_{1})^{-1}
\int_{0}^{\epsilon_{0}+\epsilon_{1}}\rmd y\,\chi(y,\epsilon_{2})$;
their equality for every $\epsilon_{2}$ forces $\chi$ to be
independent of its second argument. This is the reason for the
saturation of table~\ref{tab:kmpidualr1}. From three consecutive sites
on, the constraint admits new solutions.

\paragraph{Multi-site trial functions.} We expand
\begin{equation}
  \label{eq:chiLaguerre}
  \chi^{(r,\,s)}(\epsilon_{-a},\,\dots,\,\epsilon_{r-1-a})
  =
  \sum_{n_{1}+\dots+n_{r}\leq s}
  \tgammars{r,\,s}_{n_{1},\,\dots,\,n_{r}}\,
  L_{n_{1}}(\epsilon_{-a})\cdots L_{n_{r}}(\epsilon_{r-1-a})
  \,,
  \qquad 1\leq a\leq r-2\,,
\end{equation}
the extreme positions $a=0$ and $a=r-1$ reducing, by the argument
above, to the two-site case. Unlike those of \eqref{eq:fLaguerre}, the
coefficients of \eqref{eq:chiLaguerre} cannot be distributed among
positions, since moving a function within $\chi$ changes $\psi$ and
hence the constraint. The constraint
\eqref{eq:kmpiRpsi} becomes a linear system for the coefficients
thanks to the identity
\begin{equation}
  \label{eq:R01Laguerre}
  \hR_{0,1}\,L_{m}(\epsilon_{0})\, L_{n}(\epsilon_{1})
  =
  \frac{1}{m+n+1}\,
  L^{(1)}_{m+n}(\epsilon_{0}+\epsilon_{1})
  \,,
\end{equation}
where $L^{(1)}_{n}$ are generalized Laguerre polynomials ($L_{n}=
L^{(0)}_{n}$), orthogonal with respect to the density $x\,\rme^{-x}$
of their argument,
\begin{equation}
  \label{eq:laguerrel1}
  L^{(1)}_{n}(x)
  \coloneqq
  \sum_{k=0}^{n}\binom{n+1}{n-k}\,\frac{(-x)^{k}}{k!}
  \,.
\end{equation}
To establish \eqref{eq:R01Laguerre}, we substitute the expansions
\eqref{eq:laguerrel} of
the Laguerre polynomials into \eqref{eq:R01f} and integrate,
\[
  \hR_{0,1}\,L_{m}(\epsilon_{0})\,L_{n}(\epsilon_{1})
  =
  \sum_{j=0}^{m+n}
  \frac{(-1)^{j}}{(j+1)!}\,
  (\epsilon_{0}+\epsilon_{1})^{j}
  \sum_{i =0}^{j}\binom{m}{i}\binom{n}{j-i}
  \,,
\]
with the convention that binomial coefficients vanish outside their
domain. By Vandermonde's identity, the inner sum is
$\binom{m+n}{j}$, and the identity
$\binom{m+n}{j}\frac{1}{(j+1)!} = \frac{1}{m+n+1}\binom{m+n+1}{m+n-j}
\frac{1}{j!}$ yields \eqref{eq:R01Laguerre}. The constraint thus amounts to
cancelling, for each product of Laguerre polynomials of the other
sites, the coefficient of each
$L^{(1)}_{n}(\epsilon_{0}+\epsilon_{1})$. In the bound
\eqref{eq:dualpsi}, only the component of $\psi$ on 
$L_{1}(\epsilon_{0})$ contributes to the numerator,
$\avgeq{\epsilon_{0}\,\psi} = -\avgeq{L_{1}(\epsilon_{0})\,\psi}$, and the
denominator reduces, by orthonormality and the identity
\eqref{eq:dualterms2}, to the rational coefficients $\widetilde{A}$.
The bounds are therefore rational multiples of $1/\pi$.

\begin{figure}[hbt]
  \centering
  \includegraphics[width=.6\textwidth]{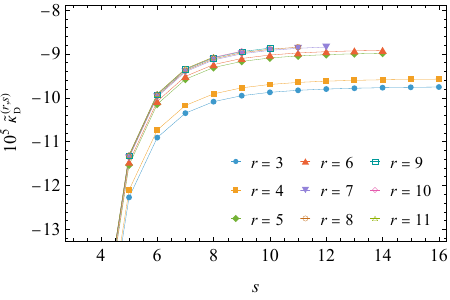}
  \caption{Lower bounds $\tkappad^{(r,s)}$ on the dynamic contribution
    to the thermal conductivity of the model \eqref{eq:kmpikernel},
    obtained from \eqref{eq:dualpsi} with functions $\chi$
    \eqref{eq:chiLaguerre} of $r = 3,\ldots,11$ consecutive sites and
    total degree $s = 3,\ldots,16$ ($s \leq 14$ for $r = 5$ and $6$,
    $s \leq 12$, $11$, $10$, $9$ and $8$ for $r = 7,\ldots,11$), in units
    $\nu \equiv \ell \equiv T \equiv 1$.}
  \label{fig:kmpikappadt}
\end{figure}

For $r=3$ (position $a=1$) and $s=2$, the constraint leaves only
$\tgammars{3,\,2}_{0,1,0}$, $\tgammars{3,\,2}_{0,2,0}$ and
$\tgammars{3,\,2}_{1,1,0} = \tgammars{3,\,2}_{0,1,1} =
-\tgammars{3,\,2}_{1,0,1}$; the third decouples and the bound remains
$16/(7\pi)$. For $s=3$, the solutions form a space of dimension $7$.
The single new solution coupled to $\tgammars{3,\,3}_{0,1,0}$,
$\tgammars{3,\,3}_{1,1,1} = \tgammars{3,\,3}_{0,1,2} =
-\tgammars{3,\,3}_{0,2,1} = -\tgammars{3,\,3}_{1,0,2}$, already
improves on $32/(15\pi)$, and the maximum over the whole space gives
\[
  \kappa(1) \geq \frac{19053568}{8321425\,\pi}\,,
\]
that is, $\tkappad^{(3,3)} \simeq -0.0003324752$.
Exact rational results are reported in table~\ref{tab:kmpidual} for
$r=3$, $4$ and $5$. For larger $r$ and $s$, the linear system is solved
in double precision, which reproduces the exact values to within
$10^{-10}$; the results are shown in \fref{fig:kmpikappadt} for
$r=3,\dots,11$, with the central position $a = \lfloor (r-1)/2 \rfloor$,
which gives the best bounds.

\begin{table}[h]
  \centering
  \begin{tabular}{||c|c|c||c|c|c||c|c|c||}
    \hline
    $r$ & $s$ & $\tkappad^{(r,s)}$ & $r$ & $s$ & $\tkappad^{(r,s)}$ & $r$ & $s$ & $\tkappad^{(r,s)}$
    \\
    \hline
    3 & 3 & -0.0003324752 & 3 & 4 & -0.0001635540 & 3 & 5 & -0.0001227391
    \\
    3 & 6 & -0.0001091110 & 3 & 7 & -0.0001035342 & 3 & 8 & -0.0001009111
    \\
    3 & 9 & -0.0000995461 & 3 & 10 & -0.0000987793 & 3 & 11 & -0.0000983220
    \\
    4 & 3 & -0.0003312923 & 4 & 4 & -0.0001620245 & 4 & 5 & -0.0001210748
    \\
    4 & 6 & -0.0001073845 & 4 & 7 & -0.0001017754 & 4 & 8 & -0.0000991342
    \\
    4 & 9 & -0.0000977585$^{*}$ & 4 & 10 & -0.0000969851$^{*}$ & 4 & 11 & -0.0000965234$^{*}$
    \\
    5 & 4 & -0.0001567290 & 5 & 5 & -0.0001153597 & 5 & 6 & -0.0001014974
    \\
    5 & 7 & -0.0000958096$^{*}$ & 5 & 8 & -0.0000931292$^{*}$ & 5 & 9 & -0.0000917327$^{*}$
    \\
    5 & 10 & -0.0000909476$^{*}$ & 5 & 11 & -0.0000904791$^{*}$ & 5 & 12 & -0.0000901858$^{*}$
    \\
    \hline
  \end{tabular}
  \caption{Lower bounds, $\tkappad^{(r,s)} \leq \kappad(1)$, on the dynamic
    contribution for the model \eqref{eq:kmpikernel}, obtained from
    \eqref{eq:dualpsi} with functions $\chi$ \eqref{eq:chiLaguerre} of
    $r = 3$, $4$ or $5$ consecutive sites and total degree $s$. Values
    without an asterisk are exact rational multiples of $1/\pi$; those
    with an asterisk were computed in double precision.}
  \label{tab:kmpidual}
\end{table}

At fixed $r$, the lower bounds converge rapidly with the degree: a fit
$\tkappad^{(r,s)} = \tkappad^{(r,\infty)} + b_{r}\, s^{-c}$ gives
$c \simeq 4.2$, practically independent of $r$. The limits do,
however, depend on $r$: $\tkappad^{(r,\infty)}\simeq -0.0000974$,
$-0.0000956$, $-0.0000895$, $-0.0000888$, $-0.0000878$ and
$-0.0000875$ for $r = 3,\dots,8$. For $r \geq 6$ and $s \geq 7$, the
increments $\tkappad^{(r,s+1)} - \tkappad^{(r,s)}$ do not depend on
$r$ to within $0.4\%$. For $r = 9$, $10$ and $11$, computed up to
$s = 10$, $9$ and $8$, we therefore add to the last computed bound the
remainder $\tkappad^{(6,\infty)} - \tkappad^{(6,s)}$, which gives
$-0.0000873$, $-0.0000872$ and $-0.0000871$. Unlike
for the upper bounds, it is the number of sites
rather than the degree that limits the precision of the lower bounds.
The limits converge as a power of $r$, separately for odd $r$, for
which the sites of $\psi$ are placed symmetrically about the 
pair $(0,1)$, and for even $r$. A fit
$\tkappad^{(r,\infty)} = \tkappad^{(\infty,\infty)} + b\, r^{-p}$
through $r = 7$, $9$ and $11$ gives $p \simeq 3.5$ and
$\tkappad^{(\infty,\infty)} \simeq -0.00008693$; through $r = 6$, $8$
and $10$, it gives $p \simeq 4.0$ and
$\tkappad^{(\infty,\infty)} \simeq -0.00008694$. Both lie within the
interval \eqref{eq:kappadinfest} obtained from the upper bounds. This
agreement must, however, be qualified. As already mentioned in
\sref{sec:dual}, unlike the upper bounds, the lower bounds are not
guaranteed to converge to $\kappad(1)$: according to
equation~\eqref{eq:gapinf}, they do so only if the flows built on $r$
consecutive sites approach $a_{\star}$ as $r\to\infty$. The agreement
shows that they come within about $3\times10^{-7}$ of $\kappad(1)$, the
width of the interval \eqref{eq:kappadinfest}, but it cannot exclude a
residual gap of that order. The best computed bounds,
$\tkappad^{(7,12)} \simeq -0.0000884471$ and $\kappad^{(6,20)} \simeq
-0.0000867666$, give the rigorous bracket
\begin{equation}
  \label{eq:kapparigorous}
  -0.0000885 < \kappad(1) < -0.0000867\,.  
\end{equation}

\subsection{Nonequilibrium steady states \label{sec:kmpiness}}

The values of $\kappad(1)$ obtained from the two variational principles
can be compared with a direct simulation of heat conduction in a
nonequilibrium steady state. We consider a
chain of $N+1$ cells, $l = -N/2,\dots,N/2$, whose
nearest neighbours exchange energy according to the kernel
\eqref{eq:kmpikernel}: the pair $(l,l+1)$ undergoes exchanges at the
rate $\htau^{l}\,\phi(\ueps)$, with the rate function $\phi$ given by
equation~\eqref{eq:kmpifrequence}, after which the pair energy is
redistributed uniformly. The end cells, $l=\pm N/2$,  are in contact
with heat baths at temperatures $T_{\pm}$ located at the cells
$\pm(N+2)/2$.

Each bath is represented by a cell of the same kind as those of the
chain, whose energy $\epsilon_{\textsc{b}}$ is drawn, at each exchange,
from the exponential distribution at the bath temperature $T_{\pm}$, and
which exchanges energy with the end cell according to the kernel
\eqref{eq:kmpikernel}. An exchange with the bath changes the energy of
the end cell from $\epsilon$ to $\epsilon' = \epsilon - \eta$, which
requires $\epsilon_{\textsc{b}} \geq \epsilon' - \epsilon$. Averaging
the kernel over the energy of the bath cell, the rate density of this
transition is
\begin{align}
  \label{eq:bathkernel}
  W_{T_{\pm}}(\epsilon\to\epsilon')
  &=
    T_{\pm}^{-1}
    \int_{\max(0,\,\epsilon'-\epsilon)}^{\infty}
    \rmd\epsilon_{\textsc{b}}\,
    \rme^{-\epsilon_{\textsc{b}}/T_{\pm}}\,
    W_{\epsilon-\epsilon'}(\epsilon,\epsilon_{\textsc{b}})
    \,,\cr
  &=
    \frac{4\,\nu}{3\,\sqrt{T_{\pm}}}\,
    \rme^{\epsilon/T_{\pm}}\,
    \operatorname{erfc}
    \big(\sqrt{\max(\epsilon,\epsilon')/T_{\pm}}\big)
    \,,
\end{align}
which satisfies detailed balance with respect to the exponential
distribution at temperature $T_{\pm}$. Its total rate is
\[
  \phi_{T_{\pm}}(\epsilon)
  =
  \frac{2\,\nu}{3}\,\sqrt{T_{\pm}}\,
  \Big[\rme^{\epsilon/T_{\pm}}
  \operatorname{erfc}\big(\sqrt{\epsilon/T_{\pm}}\big)
  + 2\sqrt{\frac{\epsilon}{\pi\,T_{\pm}}}\,\Big]
  \,.
\]
With probability $\epsilon\,W_{T_{\pm}}(\epsilon\to0)/\phi_{T_{\pm}}(\epsilon)$,
the cell gives up to the bath a uniformly distributed fraction of its
energy; otherwise, it receives from the bath an energy whose density
is proportional to $\operatorname{erfc}(\sqrt{(\epsilon+x)/T_{\pm}})$,
$x>0$, sampled by rejection from the exponential distribution of mean
$T_{\pm}$.

The process is integrated exactly by kinetic Monte Carlo. Each of the
$N+2$ pairs of neighbouring cells, including the two pairs formed by
the end cells and the bath cells at temperatures $T_{-} = \tfrac{1}{2}$
and $T_{+} = \tfrac{3}{2}$, carries an exponential clock whose rate is
the total exchange rate of that pair; the next event is that of the
pair whose clock rings first, after which the clocks of that pair and
of its two neighbours are redrawn with their updated rates. Initial
energies are drawn from exponential distributions at local
temperatures interpolating between those of the baths with $T^{3/2}$
linear in the position, which is the stationary profile of Fourier's
law when the conductivity scales as $\sqrt{T}$. Along each trajectory,
we record the time averages of the cell energies, which define the
local temperatures $T_{l} = \avgneq{\epsilon_{l}}$, and of the current
between each pair of neighbouring cells. The latter is estimated from
the conditional mean of the exchange, which has a smaller variance
than the sum of the actual exchanges, also recorded as a check. For
pairs of cells of the chain, this conditional mean is
$\htau^{l}\,j(\ueps)$, given by \eqref{eq:kmpicourant}. For the two
pairs involving a bath cell, it follows from the kernel
\eqref{eq:bathkernel}: the mean rate at which an end cell of energy
$\epsilon$ receives energy from the bath at temperature $T_{\pm}$ is
\begin{align}
  \label{eq:bathcurrent}
  j_{T_{\pm}}(\epsilon)
  &\coloneqq
    \int_{0}^{\infty}\rmd\epsilon'\,(\epsilon'-\epsilon)\,
    W_{T_{\pm}}(\epsilon\to\epsilon')
    \,,\cr
  &=
    T_{\pm}\,\phi_{T_{\pm}}(\epsilon)
    \Big(\frac{3}{4}-\frac{\epsilon}{T_{\pm}}\Big)
    + \frac{2\,\nu}{3\,\sqrt{\pi}}\,\epsilon^{3/2}
    \,,
\end{align}
which vanishes on average when the end cell is at equilibrium at
$T_{\pm}$.

Each trajectory is run until every pair has undergone a prescribed
number of exchanges. Successive trajectories continue from the final
configuration of the previous one and are grouped in bunches, the
first of which is discarded to remove the transient; statistical
errors are estimated from the fluctuations between bunches.

In the steady state, the temperature varies along the chain. We keep
the units $\nu \equiv \ell \equiv 1$ but restore the dependence on $T$,
$\kappa(T)/\kappa(1) = \sqrt{T}$, in terms of which Fourier's law
reads
\begin{equation}
  \label{eq:fourierT32}
  \avgneq{j}
  =
  -\kappa(1)\,\sqrt{T}\,\frac{\rmd T}{\rmd x}
  \,.
\end{equation}
In a chain of $N+1$ cells, let $\avgneq{\htau^{l}\,j}$ denote the
stationary current between neighbouring cells $l$ and $l+1$, which,
for the two pairs involving a bath cell, is given by
$\mp\avgneq{j_{T_{\pm}}(\epsilon_{\pm N/2})}$, and
$T_{l} = \avgneq{\epsilon_{l}}$ the temperature of cell $l$, with
$T_{\pm(N+2)/2} = T_{\pm}$ for the bath cells. By analogy with
Fourier's law \eqref{eq:fourierT32}, we define the finite-size estimate of
$\kappa(1)$ to be
\begin{equation}
  \label{eq:kappaNsum}
  \kappa_{N}(1)
  \coloneqq
  -\,\frac{\sum_{l}\avgneq{\htau^{l}\,j}}
  {\sum_{l}\sqrt{T_{l,l+1}}\,(T_{l+1}-T_{l})}
  \,,
\end{equation}
where the inter-cell temperature is defined as $T_{l,l+1} \coloneqq
\frac{1}{2}(T_{l}+T_{l+1})$ and the sums run over the 
$N+2$ pairs of neighbouring cells. 
In the stationary state, energy conservation makes the currents equal,
$\avgneq{\htau^{l}\,j} = \avgneq{j}$ for every $l$, so that the numerator
of \eqref{eq:kappaNsum} is $(N+2)\,\avgneq{j}$; summing the measured
currents over all pairs reduces their statistical uncertainty. Since
both the kernel \eqref{eq:kmpikernel} and the bath kernel
\eqref{eq:bathkernel} are homogeneous in the energies, multiplying
both bath temperatures by a common factor multiplies the energies by
the same factor and the rates by its square root, so that
$\kappa_{N}(1)$ depends on the bath temperatures only through
$T_{+}/T_{-} = 3$. This dependence is a finite-size effect, and
$\kappa_{N}(1)$ converges to $\kappa(1)$ as $N\to\infty$.

\begin{figure}[tbh]
  \centering
  \includegraphics[width=.6\textwidth]{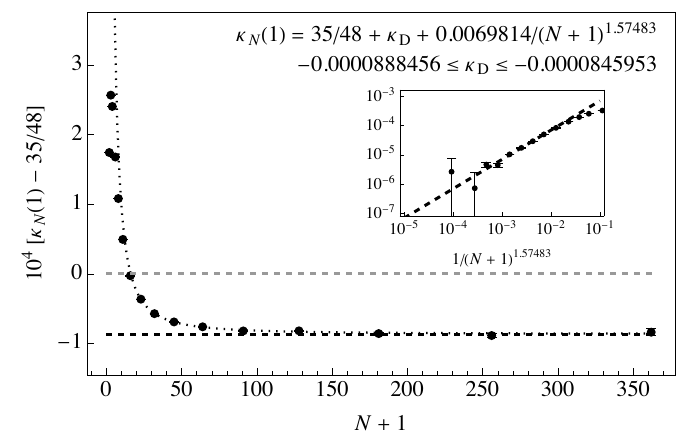}
  \caption{Finite-size conductivity $\kappa_{N}(1)$ of the model
    \eqref{eq:kmpikernel}, obtained from nonequilibrium steady-state
    simulations of chains of $N+1$ cells between two heat baths,
    minus the static contribution $\kappas(1) = 35/48$ and multiplied
    by $10^{4}$, in units
    $\nu \equiv \ell \equiv 1$. The dotted curve is the fit
    \eqref{eq:kappaNfit} of the sizes $N \geq 22$, with fitted exponent
    $p \simeq 1.58$, and the dashed line its limit $\kappad(1)$.
    Inset: the positive values of the finite-size correction
    $\kappa_{N}(1) - \kappas(1) - \kappad(1)$
    against $(N+1)^{-p}$, on logarithmic scales; the dashed line is
    $b\,(N+1)^{-p}$.
  }
  \label{fig:kmpiness}
\end{figure}

The results, for $N$ from $1$ to $361$, are shown in
\fref{fig:kmpiness}. The finite-size corrections change sign between
$N = 10$ and $N = 15$. For $N \geq 22$, they are well described by 
\begin{equation}
  \label{eq:kappaNfit}
  \kappa_{N}(1) = \kappas(1) + \kappad(1) + b\,(N+1)^{-p}
  \,,
\end{equation}
where the amplitude $b$, the exponent $p$ and $\kappad(1)$ are fitted
parameters. A fit of the nine sizes $N = 22,\dots,361$ gives
$b \simeq 0.0070$, $p \simeq 1.58$ and, at the $95\%$ confidence
level,
\begin{equation}
  \label{eq:kappadness}
  -0.0000888 \leq \kappad(1) \leq -0.0000846
  \,,
\end{equation}
in agreement with the estimate \eqref{eq:kappadinfest}. This interval
contains the rigorous bracket \eqref{eq:kapparigorous} obtained from the
best computed upper and lower bounds.
The simulations thus resolve the dynamic contribution, four
orders of magnitude smaller than the static one, to within a few
percent, which requires a relative precision of about $3\times10^{-6}$
on the conductivity.

\section{Conclusion \label{sec:conclusion}}

We have derived the Green--Kubo formula for the thermal conductivity
of stochastic energy exchange processes from the Helfand moment, and
characterized its dynamic contribution by a pair of complementary
variational principles. The first, due to Varadhan, Yau and Spohn,
expresses the conductivity as an infimum over local functions and
yields convergent upper bounds. The second, prompted by a lower bound
of Gao and formulated for lattice gases by Shapira, expresses it as a
maximum over flows whose divergence telescopes and yields lower
bounds. Both principles are attained at
the same function, the part of the nonequilibrium steady state that
carries the current. The structure is the same as that of the
Dirichlet and Thomson principles of homogenization theory, and the
simplest trial functions give the analogue of the Wiener bounds.

For the KMP model, the gradient structure of the current makes the
simplest trial functions of both principles optimal. For the
non-gradient model with an exchange rate proportional to the square
root of the energies, a single two-cell trial function proves that the
conductivity is strictly positive. Systematic families of polynomial
trial functions give upper bounds which converge slowly with the
degree and lower bounds which converge slowly with the number of
sites. The slow convergence in the degree stems from the factor
$\sqrt{\epsilon_{0}+\epsilon_{1}}$ of the current
\eqref{eq:kmpicourant}, which is proportional to the exchange
frequency \eqref{eq:kmpifrequence} and is not a polynomial.
Adding half-integer powers of the energies to the polynomial trial
functions accelerates the convergence considerably: for two-cell trial
functions of degree $s=6$, the distance of the upper bound to its
limit as $s\to\infty$ drops from $4\times10^{-6}$ to
$1.5\times10^{-9}$. The extrapolations of the two families of bounds
agree, to within about $3\times10^{-7}$, on the value of the dynamic
contribution, $\kappad(1)\simeq-0.0000869$, 
which is about $10^{4}$ times smaller than the static contribution
$\kappas(1) = 35/48$. Since only the upper bounds are guaranteed to
converge, this agreement does not exclude a residual gap of that order
between the limit of the lower bounds and $\kappad(1)$. The conductivity of
this model is thus essentially determined by its static contribution,
while the dynamic correction remains numerically accessible with
rigorous error bars \eqref{eq:kapparigorous}, where the lower end, obtained
in double precision, is rounded outward by far 
more than the numerical error, below $10^{-10}$.
Nonequilibrium steady-state simulations give a
consistent value, at the $95\%$ level, \eqref{eq:kappadness}.

Two features of the non-gradient model were used in the construction
of lower bounds: the dependence of the kernel on the total energy
only, which makes the constraint \eqref{eq:cobord} explicit through
the redistribution operator $\hR_{0,1}$, and the polynomial structure of
the corresponding equilibrium averages, which makes the bounds
rational multiples of $1/\pi$. For stochastic exchanges based on
mechanical models \cite{Gaspard:2008PRLHeat, Gaspard:2008NJPHeat, 
Gaspard:2017Dynamical, Balint:2017Limiting}, the kernel depends
separately on the two energies, and admissible flows need not be
variations of local functions. The same holds in Gao's treatment
\cite{Gao:2026Nonlinear} of the ball--piston chain
described in reference~\cite{Balint:2017Limiting}.
These kernels are also more efficient: in units of the mean exchange
frequency, the static contribution equals $1$ for such models,
compared with $1/2$ for the KMP model and $35/48$ for the model
\eqref{eq:kmpikernel}. In a collision, the energy exchanged
is the difference of the kinetic energies associated with the normal
components of the velocities, at a rate proportional to their
difference; since these components are normally distributed, the mean
square of the energy exchanged per collision, weighted by the
collision rate, is $2\,T^{2}$, whatever the dimension. By the second
line of equation~\eqref{eq:kappas}, the static contribution thus
equals the collision frequency.
Extending the construction of lower
bounds to such kernels is a natural next step. 

\ack
TG is financially supported by the Fonds de la Recherche
Scientifique F.R.S.-FNRS. PG thanks the Universit\'e Libre de
Bruxelles (ULB) for support.
During the preparation of this manuscript, the authors used Claude
(Anthropic, Claude Opus 5.5) to edit and restructure the text, to check
derivations, and to write the code that regenerated
figure~\ref{fig:kmpiness} from the original simulation data,
reproducing the authors' earlier analysis. The authors reviewed and
verified all AI-assisted content and take full responsibility for the
content of the paper.

\section*{Data availability statement}

The data that support the findings of this study are available upon
reasonable request from the authors.

\section*{References}

\providecommand{\newblock}{}

\end{document}